\documentclass[trackchanges,twocolumn]{aastex701}
\usepackage{amsmath} 
\usepackage{url}
\usepackage[normalem]{ulem}
\usepackage{cancel}
\usepackage{hyperref}

\usepackage{booktabs}
\usepackage{longtable,array}
\newcommand{\rev}[1]{#1}
\newcommand{\selcell}[2]{\parbox[t]{#1\columnwidth}{\strut\hspace{0pt}#2\strut}}

\def\aap{Astronomy and Astrophysics}

\def\apjs{ApJS}
\def\apjl{ApJL}

\graphicspath{ {./figs/} }

\begin{document}

\title{Faraday Complexity and Depolarisation in 100 Complex Radio Sources from SPICE-RACS DR2}

\author[orcid=0009-0008-3561-9926]{Dipanjan Banerjee}
\affiliation{Department of Physics, Banwarilal Bhalotia College, Asansol, West Bengal, Pin: 713303, India}
\email[show]{dipanjanbanerjee20@gmail.com} 

\author[orcid=0000-0002-8566-9955]{Abhik Ghosh}
\affiliation{Department of Physics, Banwarilal Bhalotia College, Asansol, West Bengal, Pin: 713303, India}
\email[show]{abhik.physicist@gmail.com}

\begin{abstract}
We present a uniform broadband polarimetric analysis of 100 Faraday-complex radio sources selected from the second data release of the Spectra and Polarisation In Cutouts of Extragalactic Sources survey (SPICE-RACS DR2), observed with the Australian Square Kilometre Array Pathfinder over $799.5$--$1087.5$~MHz. Sources were ranked by the significance of their additional Faraday dispersion and the width of their Faraday spectrum, rather than by rotation measure (RM) alone. We fit the fractional Stokes $Q$ and $U$ spectra with a Bayesian QU-fitting framework comparing five models built from one or two external Faraday dispersion (EFD) components and an explicit instrumental leakage term. Leakage is required in 93 sources, with small amplitudes ($\lesssim1.6$~per cent in all but one) but fitted RMs that cluster into two narrow, field-dependent groups. Although half the sample formally prefers two EFD components, the second is unconstrained in most cases, and only 9 sources show two well-determined components. For single-component sources, the depolarisation slope $\beta$ is tightly anti-correlated with the Faraday dispersion ($r=-0.89$), consistent with an effective Gaussian dispersion of Faraday depths within the beam, whereas re-polarisation (35~per cent) is concentrated in Faraday-thin sources. At least one component matches the Galactic foreground RM in nearly half the sample, and the anti-correlation between RM and Galactic latitude vanishes once the foreground is subtracted, showing that much of the observed rotation is Galactic rather than intrinsic. For the subset with redshifts ($N=28$), we find no robust evidence for evolution of the rest-frame Faraday dispersion with redshift or radio luminosity.
\end{abstract}


\section{Introduction}
\label{sec:intro}

Magnetic fields are a fundamental component of galaxies, galaxy groups, clusters, and the large-scale structure of the Universe. They are observed over a wide range of physical scales, yet their origin, strength, structure, and evolution remain poorly constrained. Radio polarimetry provides a powerful probe of cosmic magnetism because linearly polarised synchrotron emission is sensitive to the magneto-ionic medium through Faraday rotation (e.g.\ \citealt{Taylor_2009, Mao_2010, Harvey_2011}). Large samples of polarised extragalactic radio sources now provide increasingly dense rotation-measure (RM) grids \citep{Loi25}, enabling studies of magnetic fields in the Milky Way, nearby galaxies, galaxy clusters, and the cosmic web \citep{Gaensler_2004, Dickey_2022, Livingston_2022, Anderson_2021, Carretti_2022, Shimwell_2022, Shimwell_2026}. The polarisation properties of radio galaxies also probe their morphology, environments, and the magnetised plasma surrounding their active galactic nuclei (AGN) \citep{OSullivan_2012, Pasetto_2016}. Understanding their intrinsic Faraday structure is therefore important when using these sources as probes of foreground magnetic fields.

Faraday rotation rotates the plane of linear polarisation by an amount proportional to $\lambda^2$ and depends on the line-of-sight integral of the thermal electron density and the magnetic field. Spatial or line-of-sight variations in Faraday rotation can produce depolarisation, encoding information about the thermal plasma and magnetic-field structure both internal and external to radio galaxies \citep{Burn_1966, Sokoloff_1998, Rossetti_2008, Pasetto_2018}. Different Faraday structures can produce similar polarisation behaviour over a limited frequency range, making broadband spectropolarimetry essential for distinguishing between physical scenarios. Modelling the complex Stokes $Q$ and $U$ spectra (\emph{QU-fitting}) can identify multiple Faraday components and constrain depolarisation mechanisms that may not be resolved by RM synthesis alone \citep{Farnsworth_2011, OSullivan_2012, Anderson_2015, OSullivan_2017, Pasetto_2018, Paul_2026}.

Wide-area polarisation surveys at different frequencies provide complementary views of this Faraday structure. Low-frequency surveys such as the LOFAR Two-Metre Sky Survey (LoTSS; \citealt{Shimwell_2022}; \rev{\citealt{OSullivan_2023, Shimwell_2026}}) provide \rev{Faraday-depth resolution of $\approx1~\mathrm{rad~m^{-2}}$. Although the LoTSS band (120--168~MHz) is narrow in frequency, the long observing wavelengths ($\lambda^2\approx3.2$--$6.2~\mathrm{m^2}$) give a large span in $\lambda^2$}. However, depolarisation increases rapidly towards longer wavelengths; for external Faraday dispersion, $|p(\lambda^2)|\propto\exp(-2\sigma_{\rm RM}^2\lambda^4)$ \citep{Burn_1966}. Consequently, sources with substantial Faraday dispersion may be strongly suppressed at metre wavelengths \citep{Gaensler_2025}. GHz-frequency surveys therefore provide an important complement.

The Spectra and Polarisation In Cutouts of Extragalactic Sources survey (SPICE-RACS; \citealt{Thomson_2023, Thomson_2026}), based on the Australian Square Kilometre Array Pathfinder (ASKAP; \citealt{Hotan_2021}), measures polarisation spectra over $799.5$--$1087.5$~MHz \rev{across the sky from the south celestial pole to declination $+49^\circ$, about 87.5~per cent of the celestial sphere ($3.5\pi$~sr; \citealt{Thomson_2026})}. Its second data release (SPICE-RACS DR2) provides Faraday-depth and polarisation measurements for a large population of extragalactic sources, making it well suited to statistical studies of Faraday complexity and depolarisation.

In \citet{Mondal26}, we demonstrated this approach using the high-RM quasar RACS\_0900$-$28\_7036 ($z\approx0.9$) from SPICE-RACS DR2. Stokes $Q$ and $U$ modelling revealed the minimum Faraday structure required by the data, even though the individual components were not resolved \rev{by the rotation-measure spread function (RMSF), i.e.\ the response of RM synthesis to a single Faraday-thin source, whose full width at half maximum ($\delta\phi$) sets the Faraday-depth resolution \citep{Brentjens_2005}}. Extending this analysis to a larger, uniformly selected sample is necessary to determine how common such complexity is and how it relates to the properties of the sources and their environments.

In this paper, we analyse $100$ Faraday-complex radio sources selected from SPICE-RACS DR2. The sample is selected using the significance of additional Faraday dispersion and the width of the Faraday spectrum relative to the RMSF, rather than simply by large RM. We apply the same Bayesian \emph{QU-fitting} framework to all sources, comparing five models consisting of one or two external Faraday-dispersion (EFD) components together with either a Faraday-thin or Burn-slab description of residual instrumental leakage. Bayesian evidence is used to select the preferred model for each source. We investigate the frequency of additional Faraday components and instrumental leakage, the effective RM dispersions and depolarisation properties, the contribution of the Galactic foreground, and the dependence of rest-frame Faraday dispersion on redshift and radio luminosity. Since most sources are unresolved or only marginally resolved by ASKAP, the measured RM dispersions are interpreted as effective, beam-averaged quantities.

The remainder of this paper is organised as follows. Section~\ref{sec:sample} describes the construction of the sample from SPICE-RACS DR2. Section~\ref{sec:polFar} introduces Faraday rotation, depolarisation, and the Bayesian models used in this work. Section~\ref{sec:results} presents the results for the full sample, while Section~\ref{sec:redepol} examines the redshift and luminosity dependence of the Faraday dispersion. Section~\ref{sec:discussion} discusses the implications and future prospects.

\section{Sample Selection from SPICE-RACS DR2}
\label{sec:sample}

\subsection{The SPICE-RACS DR2 parent catalogue}
\label{sec:parent}

SPICE-RACS DR2 \citep{Thomson_2026}, built on the Rapid ASKAP Continuum Survey (RACS; \citealt{McConnell_2020}), provides broadband spectropolarimetric observations of extragalactic radio sources with ASKAP, covering roughly $3.5\pi$~sr over $799.5$--$1087.5$~MHz. The survey includes $72$ or $36$ spectral channels at angular resolutions of $11.8$--$75.9$~arcsec across beams, yielding a $\lambda^2$ coverage of $0.076$--$0.14~\mathrm{m^2}$ and \rev{an RMSF FWHM of $\delta\phi=63\pm3~\mathrm{rad~m^{-2}}$. The largest Faraday-depth scale to which the data are sensitive is $\phi_{\rm max\mbox{-}scale}\approx41~\mathrm{rad~m^{-2}}$, and the maximum detectable Faraday depth is $\phi_{\rm max}\approx1250~\mathrm{rad~m^{-2}}$ for the 72-channel data (4~MHz channels, $|b|<10^\circ$) and $\approx630~\mathrm{rad~m^{-2}}$ for the 36-channel data (8~MHz channels, $|b|>10^\circ$; \citealt{Thomson_2026})}. Typical Stokes $Q/U$ sensitivities reach $\sim 40~\mu\mathrm{Jy~beam^{-1}}$ \citep{Gaensler_2025}. This combination of broad fractional bandwidth and large sky coverage makes SPICE-RACS DR2 well suited to a statistical study of Faraday complexity and depolarisation.

Our goal is to assemble a sample of the $100$ highest-ranked Faraday-complex sources, rather than a single high-priority target as in \citet{Mondal26}. We therefore ran our selection pipeline in a ``candidate discovery'' mode on the SPICE-RACS DR2 polarisation catalogue \rev{\citep{Thomson_2025}}. The pipeline proceeds in two stages: (i) hard quality and physical cuts that remove unreliable or instrumentally contaminated measurements, and (ii) a weighted ranking that prioritises sources with the strongest evidence for Faraday complexity. The criteria are summarised in Table~\ref{tab:sample_selection}.

\subsection{Quality and instrumental filters}
\label{sec:quality}

To ensure reliable polarimetric measurements we required a polarised signal-to-noise ratio $\mathrm{SNR}_{\rm pol}>9$, a reliable RM (\texttt{goodRM\_flag=True}) and a reliable Stokes-$I$ model (\texttt{goodI\_flag=True}) with a reduced $\chi^2 < 5$ for the Stokes-$I$ fit. Sources flagged for instrumental leakage, channel-level problems or a failed Stokes-$I$ fit were rejected, and the fractional leakage was required to be below $5$~per cent. We required at least $20$ usable spectral channels to guarantee adequate $\lambda^2$ sampling for QU-fitting, and a distance from the beam centre of $\leq 1.0$ (in the catalogue's beam-distance units) to avoid poorly calibrated regions at the edges of the ASKAP primary beam.

Additional polarisation-quality thresholds were applied: a fractional polarisation $p>0.5$~per cent, a polarised intensity $P>3~\mathrm{mJy~beam^{-1}}$, a Faraday dispersion function (FDF) noise RMS below $1~\mathrm{mJy~beam^{-1}}$, uncertainties on the observed and de-rotated polarisation angles below $30^\circ$, and \rev{a ratio below $0.7$ between the uncertainty on the
band-averaged Stokes $Q$ (and $U$) flux density and the polarised
intensity, i.e.\ $\sigma_Q/P<0.7$ and $\sigma_U/P<0.7$ (catalogue columns
\texttt{stokesQ\_err}, \texttt{stokesU\_err} and \texttt{polint};
\citealt{Thomson_2026}), which rejects components whose $Q$ and $U$
measurements are noise-dominated}. In contrast to \citet{Mondal26}, we retained blended sources \rev{(catalogue \texttt{is\_blended\_flag}=True, i.e.\ another component lies within one PSF width; \citealt{Thomson_2026})}, as many complex radio galaxies are intrinsically multi-component.

\subsection{Faraday rotation criteria}
\label{sec:rmcriteria}

In \citet{Mondal26} we targeted high-RM sources ($|{\rm RM}|>400~\mathrm{rad~m^{-2}}$). Here we deliberately avoided biasing the sample towards extreme RMs, since depolarisation is not restricted to such sources. We required $22 < |{\rm RM}| < 2000~\mathrm{rad~m^{-2}}$ and an RM significance $>5\sigma$. \rev{The lower limit, about $\delta\phi/3$, keeps the astrophysical Faraday-depth peak separate from residual instrumental leakage near $0~\mathrm{rad~m^{-2}}$ (Section~\ref{sec:depolmodels}). The upper limit only rejects spurious RM-synthesis peaks and removes no source from the final sample (Section~\ref{sec:ranking}).} To favour sources whose Faraday rotation is not dominated by the Galactic foreground, we computed the RM excess relative to the local RM environment, $\Delta{\rm RM} = {\rm RM}_{\rm src} - \langle{\rm RM}\rangle_{\rm local}$, estimated from the nearest-neighbour RM ensemble, and required $\Delta{\rm RM}/\sigma_{\Delta{\rm RM}}>3$. The foreground estimate was required to be reliable, with at least $5$ neighbouring sources within a maximum angular separation of $10^\circ$. No explicit Galactic-latitude cut and no cut on the local RM scatter were applied. \rev{The local foreground estimate is used only for this selection and is not subtracted from the data. The QU fits (Section~\ref{sec:methods}) use the observed spectra, so the fitted RMs include the Galactic contribution, which we assess against the Galactic RM reconstruction of \citet{Hutschenreuter_2022} in Section~\ref{sec:galactic_RM}.}

\subsection{Faraday complexity criteria}
\label{sec:complexity}

Faraday complexity here refers to deviations from the simplest Faraday-thin scenario, in which all polarised emission originates from a single component with one characteristic rotation measure. Complexity can arise when multiple emitting regions with different Faraday depths are present, when internal Faraday rotation occurs within the emitting plasma, or when turbulent magneto-ionic media introduce a distribution of RM values across the observed emission. Such complexity produces broadened or asymmetric Faraday dispersion functions (FDFs) and wavelength-dependent depolarisation \citep{Farnsworth_2011, Anderson_2015, OSullivan_2017}.

We required a significant additional Faraday dispersion, $\sigma_{\rm add}/\delta\sigma_{\rm add}>5$, and a broadened Faraday spectrum, ${\rm RM}_{\rm width}/{\rm RMSF}_{\rm FWHM}>0.5$. Here ${\rm RM}_{\rm width}$ is the measured FWHM of the FDF from RM synthesis, and ${\rm RMSF}_{\rm FWHM}$ is the FWHM of the RMSF, i.e.\ the instrumental Faraday resolution; values approaching or exceeding unity indicate Faraday-depth structure beyond the instrumental response. The catalogue complexity flags (\texttt{complex\_flag} and \texttt{complex\_M2\_CC\_flag}) were \emph{not} made mandatory, but were used to award a ranking bonus (Section~\ref{sec:ranking}).

\subsection{Spectral and morphological criteria}
\label{sec:morph}

We restricted the spectral index to $-2.0<\alpha<1.0$, with an uncertainty $<0.5$ and a significance $>1\sigma$, to remove sources with poorly constrained or unphysical Stokes-$I$ spectra. \rev{Because $\alpha$ is measured over only 800--1088~MHz, poorly constrained Stokes-$I$ fits can return extreme values. The adopted range covers extragalactic synchrotron sources from steep-spectrum lobes ($\alpha\approx-1.5$) to flat or inverted, self-absorbed cores ($\alpha\gtrsim0$), and rejects values that more likely arise from failed fits. The final sample ($-1.73<\alpha<+0.71$) lies well inside it at both ends.} To remove unreliable source models we required a fitted major axis $\geq 3''$, minor axis $\geq 0.5''$ and axis ratio $\geq 1$, and rejected sources with more than $30$ fitted Gaussian components. \rev{These cuts are sanity checks on the catalogue Gaussian source model,
not a selection on physical size. They are applied to the fitted
(beam-convolved) axes, \texttt{maj\_axis} and \texttt{min\_axis}, which
cannot be smaller than the PSF ($\geq11.8''$ in RACS-low3). The limits of
$3''$ and $0.5''$, and the requirement major/minor $\geq1$, therefore reject
only components with failed, zero or undefined Gaussian fits, and do not
restrict the angular size of genuine sources. The limit on the number of
Gaussian components in the source-finding island
(\texttt{N\_Gaus}~$\leq30$) removes heavily confused islands, for which the
decomposition into components, and hence the Stokes-$I$ model used to
normalise $q$ and $u$, is unreliable.}

\subsection{Ranking and final sample}
\label{sec:ranking}

Sources passing all cuts were ranked using a weighted score in which Faraday complexity dominates. The largest weights were assigned to the $\sigma_{\rm add}$ significance (5.0) and ${\rm RM}_{\rm width}/{\rm RMSF}_{\rm FWHM}$ (5.0), followed by the RM-excess significance (4.0), $\mathrm{SNR}_{\rm pol}$ (3.0), fractional polarisation (2.0) and RM significance (2.0). Absolute RM, source axis ratio and spectral index were given the lowest weight (1.0 each). The $100$ highest-ranked sources form our final sample.

\begin{table}[ht]
\centering
\small
\setlength{\tabcolsep}{3pt}
\caption{Selection criteria for the $100$ Faraday-complex sources from SPICE-RACS DR2.}
\label{tab:sample_selection}
\begin{tabular}{lll}
\hline
\selcell{0.33}{Parameter} & \selcell{0.28}{Criterion} & \selcell{0.35}{Description} \\
\hline
\multicolumn{3}{l}{\textit{Quality and instrumental}} \\
\selcell{0.33}{$\mathrm{SNR}_{\rm pol}$} & \selcell{0.28}{$>9$} & \selcell{0.35}{Polarised S/N} \\
\selcell{0.33}{\texttt{goodRM}, \texttt{goodI} flags} & \selcell{0.28}{True} & \selcell{0.35}{Reliable RM and Stokes-$I$} \\
\selcell{0.33}{Stokes-$I$ $\chi^2_{\rm red}$} & \selcell{0.28}{$<5$} & \selcell{0.35}{Stokes-$I$ fit quality} \\
\selcell{0.33}{Leakage} & \selcell{0.28}{$<0.05$} & \selcell{0.35}{Instrumental leakage} \\
\selcell{0.33}{$N_{\rm chan}$} & \selcell{0.28}{$\geq20$} & \selcell{0.35}{Usable channels} \\
\selcell{0.33}{Beam distance} & \selcell{0.28}{$\leq1.0$} & \selcell{0.35}{Distance from beam centre} \\
\selcell{0.33}{$p$} & \selcell{0.28}{$>0.5\%$} & \selcell{0.35}{Fractional polarisation} \\
\selcell{0.33}{$P$} & \selcell{0.28}{$>3$~mJy~beam$^{-1}$} & \selcell{0.35}{Polarised intensity} \\
\selcell{0.33}{\rev{$\sigma_Q/P$, $\sigma_U/P$}} & \selcell{0.28}{\rev{$<0.7$}} & \selcell{0.35}{\rev{Stokes $Q$, $U$ uncertainty relative to $P$}} \\
\selcell{0.33}{Polarisation angle errors} & \selcell{0.28}{$<30^\circ$} & \selcell{0.35}{Observed and de-rotated angles} \\
\hline
\multicolumn{3}{l}{\textit{Faraday rotation}} \\
\selcell{0.33}{$|{\rm RM}|$} & \selcell{0.28}{$22$--$2000$ rad~m$^{-2}$} & \selcell{0.35}{Absolute RM range} \\
\selcell{0.33}{RM significance} & \selcell{0.28}{$>5\sigma$} & \selcell{0.35}{Significant RM} \\
\selcell{0.33}{$\Delta{\rm RM}/\sigma_{\Delta{\rm RM}}$} & \selcell{0.28}{$>3$} & \selcell{0.35}{RM excess significance} \\
\selcell{0.33}{$N_{\rm nn}$, $\theta_{\rm nn,max}$} & \selcell{0.28}{$\geq5$, $<10^\circ$} & \selcell{0.35}{Local RM ensemble} \\
\hline
\multicolumn{3}{l}{\textit{Faraday complexity}} \\
\selcell{0.33}{$\sigma_{\rm add}/\delta\sigma_{\rm add}$} & \selcell{0.28}{$>5$} & \selcell{0.35}{Additional Faraday dispersion} \\
\selcell{0.33}{$\frac{\rm RM_{\rm width}}{\rm RMSF_{\rm FWHM}}$} & \selcell{0.28}{$>0.5$} & \selcell{0.35}{Faraday-width excess relative to the RMSF} \\
\selcell{0.33}{Complexity flags} & \selcell{0.28}{Ranking bonus} & \selcell{0.35}{\texttt{complex\_flag}, \texttt{complex\_M2\_CC\_flag}} \\
\hline
\multicolumn{3}{l}{\textit{Spectral and morphological}} \\
\selcell{0.33}{$\alpha$} & \selcell{0.28}{$-2.0$ to $1.0$} & \selcell{0.35}{Spectral index range} \\
\selcell{0.33}{$\sigma_\alpha$, $\alpha/\sigma_\alpha$} & \selcell{0.28}{$<0.5$, $>1$} & \selcell{0.35}{Spectral index reliability} \\
\selcell{0.33}{Major / minor axis} & \selcell{0.28}{$\geq3''$ / $\geq0.5''$} & \selcell{0.35}{Fitted source extension} \\
\selcell{0.33}{$N_{\rm Gauss}$} & \selcell{0.28}{$\leq30$} & \selcell{0.35}{Fit complexity} \\
\hline
\end{tabular}
\end{table}

\begin{figure}
\centering
\includegraphics[width=\columnwidth]{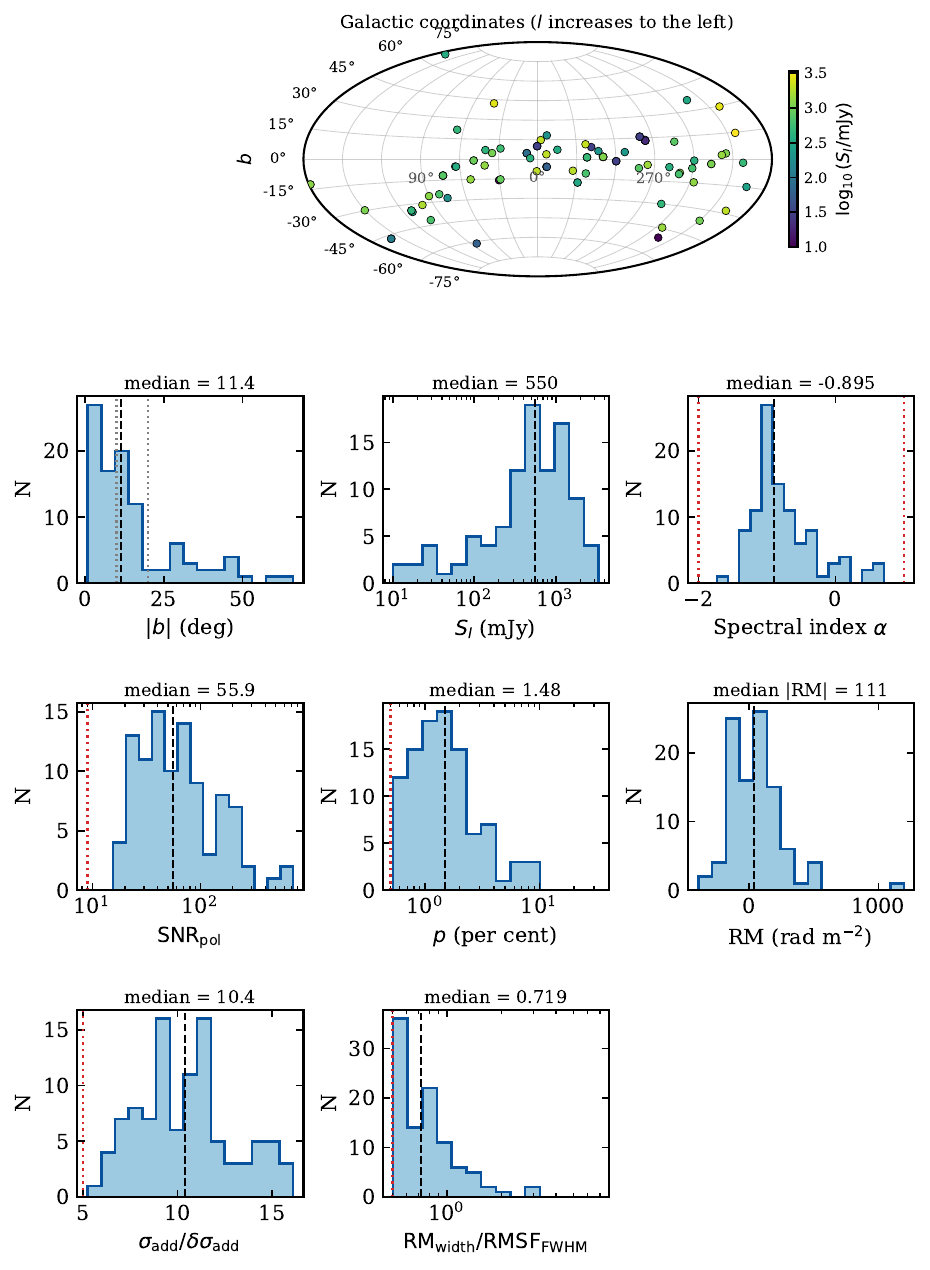}
\caption{Properties of the 100 selected Faraday-complex sources.
Top: sky distribution in Galactic coordinates (Aitoff projection, $l$
increasing to the left), colour-coded by Stokes-$I$ flux density $S_I$.
Remaining panels, left to right and top to bottom: histograms of $|b|$,
$S_I$, spectral index $\alpha$, polarised signal-to-noise ratio
$\mathrm{SNR}_{\rm pol}$, fractional polarisation $p$, catalogue RM,
$\sigma_{\rm add}/\delta\sigma_{\rm add}$ and
${\rm RM}_{\rm width}/{\rm RMSF}_{\rm FWHM}$. Dashed black lines mark the
sample medians, whose values are given above each panel (for RM, the median
of $|{\rm RM}|$ is quoted instead and no line is drawn). Dotted red lines
show the selection thresholds (Table~\ref{tab:sample_selection}), and dotted
grey lines in the $|b|$ panel mark $|b|=10^\circ$ and $20^\circ$.}
\label{fig:sample_properties}
\end{figure}

The final sample spans $64$ ASKAP tiles, with declinations from $-65.3^\circ$ to $+41.3^\circ$ and Galactic latitudes $0.8^\circ<|b|<66.1^\circ$; $77$ sources lie at $|b|<20^\circ$ and $45$ at $|b|<10^\circ$. Their polarised signal-to-noise ratios range from $15.6$ to $726$ (median $56$), with fractional polarisations of $0.5$--$33$~per cent (median $1.5$~per cent). Catalogue rotation measures range from $-394.5$ to $+1197.4~\mathrm{rad~m^{-2}}$ ($56$ positive and $44$ negative), with a median $|{\rm RM}|$ of $111~\mathrm{rad~m^{-2}}$, and the RM excess relative to the local environment has a median significance of $71\sigma$. The Faraday-complexity metrics span $\sigma_{\rm add}/\delta\sigma_{\rm add}=5.3$--$16.1$ (median $10.4$) and ${\rm RM}_{\rm width}/{\rm RMSF}_{\rm FWHM}=0.50$--$6.9$ (median $0.72$). The sources have Stokes-$I$ spectral indices of $-1.73<\alpha<+0.71$ (median $-0.89$) and total flux densities from $5.5$~mJy to $3.4$~Jy (median $\approx550$~mJy). Of the $100$ sources, $66$ carry the catalogue \texttt{complex\_flag} and $21$ also carry \texttt{complex\_M2\_CC\_flag}, while $73$ are flagged as blended, confirming that rejecting blends would have removed most of the complex candidates. Fifty-five sources have $31$--$36$ spectral channels and $45$ have $67$--$72$ channels. The distributions of the main properties are shown in Figure~\ref{fig:sample_properties}.


\rev{We did not apply a Galactic-latitude cut. The sample is defined by Faraday complexity, and we preferred to measure the Galactic contribution to the rotation and dispersion (Section~\ref{sec:galactic_RM}) rather than assume it. A cut at $|b|>20^\circ$ would also leave only 23 sources, too few for the statistical tests of Sections~\ref{sec:results} and \ref{sec:redepol}. These 23 high-latitude sources are nevertheless the cleanest subset, and we identify them as such in Section~\ref{sec:galactic_RM}.}

\rev{The catalogue RMs of the sample lie within the maximum detectable Faraday
depth of the survey (Section~\ref{sec:parent}). Only RACS\_1754$-$23\_4870
(${\rm RM}=1197~\mathrm{rad~m^{-2}}$, $b=0.8^\circ$) exceeds
$|{\rm RM}|=630~\mathrm{rad~m^{-2}}$, and it lies in the 72-channel region,
where $\phi_{\rm max}\approx1250~\mathrm{rad~m^{-2}}$; all other sources have
$|{\rm RM}|<500~\mathrm{rad~m^{-2}}$. Near $\phi_{\rm max}$, depolarisation
within a channel becomes important. For RACS\_1754$-$23\_4870 it reduces $p$
by factors of 0.93 at 1087.5~MHz and 0.59 at 799.5~MHz. For the eight other
sources with $300<|{\rm RM}|<500~\mathrm{rad~m^{-2}}$ the reduction at
799.5~MHz is at most 15~per cent, and for $|{\rm RM}|\leq300~\mathrm{rad~m^{-2}}$
it is below 3 and 12~per cent for the 72- and 36-channel data, respectively.
Our models do not include this effect, so the fitted $\sigma_{\rm RM}$ and
$\beta$ of RACS\_1754$-$23\_4870 should be regarded as upper limits on the
astrophysical depolarisation. Three fitted second EFD components lie at
$780$--$910~\mathrm{rad~m^{-2}}$ (RACS\_0705$-$14\_6719, RACS\_1223$-$64\_7737
and RACS\_2236+28\_5015); all have $\sigma_{\rm RM}\approx19$--$22~\mathrm{rad~m^{-2}}$
and are almost completely depolarised across the band, and the last lies
beyond $\phi_{\rm max}$ of its 36-channel data, so we do not interpret their RMs.}

Since many of the sources are at most marginally resolved at ASKAP resolution (only $71$ of the $100$ have a non-zero deconvolved major axis), the Faraday properties derived in Section~\ref{sec:results} should be interpreted as effective, beam-averaged properties of the polarised emission rather than direct measurements of spatially resolved RM structure \citep{Anderson_2015, Anderson_2016, OSullivan_2017, Pasetto_2018, Sun_2025}. In particular, the inferred $\sigma_{\rm RM}$ values trace line-of-sight and beam-averaged Faraday fluctuations, which may arise from unresolved sub-beam structure, multiple emitting regions or turbulent foreground magneto-ionic media.

\section{Faraday Rotation and \rev{Depolarisation} Models}
\label{sec:polFar}

\subsection{Faraday rotation and depolarisation}
\label{sec:faraday}

Polarised emission from radio galaxies is produced by synchrotron radiation from relativistic electrons and is intrinsically linearly polarised \citep{Rybicki_Lightman_1979}. \rev{As it propagates through magnetised thermal plasma, its polarisation angle is rotated by an amount set by the line-of-sight integral of the electron density times the parallel magnetic field (Equation~\ref{eq:phi}). Broadband polarimetry therefore measures (i) the RM, which constrains the strength and direction of $B_\parallel$, weighted by $n_e$, in the Faraday-rotating medium, and (ii) the change of $p$ with wavelength, which constrains how much the RM varies across the beam or along the line of sight, i.e.\ the turbulent or structured part of that medium. The rotating medium may lie inside the source, in its environment or in the foreground \citep{Gaensler_2005}.} The complex linear polarisation is
\begin{equation}
P = Q + iU = p\,I\,e^{2i\psi},
\end{equation}
where $p=\sqrt{q^2+u^2}$ is the fractional polarisation, $q=Q/I$, $u=U/I$, and $\psi=\tfrac{1}{2}\tan^{-1}(u/q)$ is the polarisation angle. Passing through a magnetised, ionised medium rotates the plane of polarisation (Faraday rotation; \citealt{Burn_1966, Sokoloff_1998, Brentjens_2005, Rossetti_2008}). The Faraday depth is
\begin{equation}
\phi(s) = 0.81\int_0^s n_e(s')\,B_\parallel(s')\,ds' \quad \mathrm{rad\,m^{-2}},
\label{eq:phi}
\end{equation}
with $n_e$ in cm$^{-3}$, $B_\parallel$ in $\mu$G and $s$ in pc \citep{Burn_1966, Ferri_2021}. \rev{For a single, uniform foreground screen that covers the emitting region with the same RM along every line of sight within the beam}, $\psi(\lambda^2)=\psi_0+\mathrm{RM}\,\lambda^2$, and the fractional polarisation is constant with wavelength. \rev{If the screen is turbulent, or has an RM gradient across the beam, different lines of sight are rotated by different amounts and $p$ decreases towards longer wavelengths \citep{Burn_1966, Sokoloff_1998}.}

Real magneto-ionic media are usually turbulent and structured. When different regions within the beam, or different depths within the source, undergo different Faraday rotation, the polarised signal partially cancels and $p$ decreases towards longer wavelengths (wavelength-dependent depolarisation). This may happen internally, where emitting and rotating plasma are mixed, or externally, through fluctuations in a foreground screen \citep{OSullivan_2012, OSullivan_2015, OSullivan_2017, Pasetto_2018, Passeto_2021, Taylor_2024}. SPICE-RACS DR2 covers $\lambda^2\approx0.076$--$0.14~\mathrm{m^2}$ with dense spectral sampling. For external dispersion, $|p|=p_0\exp(-2\sigma_{\rm RM}^2\lambda^4)$, so \rev{a component with $\sigma_{\rm RM}=5~\mathrm{rad\,m^{-2}}$ keeps 75~per cent of $p_0$ at 1087.5~MHz but only 37~per cent at 799.5~MHz. At $\sigma_{\rm RM}=10~\mathrm{rad\,m^{-2}}$ these fractions fall to 32 and 2~per cent, and for $\sigma_{\rm RM}\gtrsim15~\mathrm{rad\,m^{-2}}$ less than 7~per cent of $p_0$ survives anywhere in the band}. The survey is therefore well suited to identifying Faraday-complex, depolarising sources \citep{Anderson_2021, Thomson_2023, Gaensler_2025, Gaensler_2025_CGM}, while components with $\sigma_{\rm RM}\gtrsim20~\mathrm{rad\,m^{-2}}$ lie close to its sensitivity limit.

\subsection{\rev{Depolarisation} models}
\label{sec:depolmodels}

ASKAP spectropolarimetry is sensitive to both astrophysical Faraday complexity and low-level instrumental leakage. Residual leakage is concentrated near ${\rm RM}\approx0~{\rm rad\,m^{-2}}$ but can be broadened by ionospheric RM variations and calibration errors \citep{Jelic_2014, Mevius_2018, Van_Eck_2025}, so we include it explicitly in the modelling. We fit the Stokes $q$ and $u$ spectra of each source with combinations of three building blocks \citep{Pirasthesis_2024}. A Faraday-thin component is
\begin{equation}
p_{\rm T}(\lambda^2)=p_0\,e^{2i(\psi_0+{\rm RM}\lambda^2)},
\label{eq:thin}
\end{equation}
external Faraday dispersion (EFD) from a turbulent foreground screen \citep{Goodlet_2004, Laing_2008, OSullivan_2017, OSullivan_2018, Brentjens_2019} is
\begin{equation}
p_{\rm EFD}(\lambda^2)=p_0\,e^{2i(\psi_0+{\rm RM}\lambda^2)}\,e^{-2\sigma_{\rm RM}^2\lambda^4},
\label{eq:efd}
\end{equation}
and a Burn slab (Faraday-thick component; \citealt{Burn_1966, Sokoloff_1998}) is
\begin{equation}
p_{\rm slab}(\lambda^2)=p_0\,e^{2i(\psi_0+\frac{1}{2}R\lambda^2)}\,\frac{\sin(R\lambda^2)}{R\lambda^2},
\label{eq:slab}
\end{equation}
where $p_0$ is the intrinsic fractional polarisation, $\psi_0$ the intrinsic polarisation angle, $\sigma_{\rm RM}$ the RM dispersion of the external screen, and $R$ the Faraday-depth extent of the slab.

The $\sigma_{\rm RM}$ in Equation~\ref{eq:efd} does not require the source to be spatially resolved. It is the dispersion of Faraday depths sampled by the polarised emission within the beam and along the line of sight, and would tend to zero for a point-like, Faraday-thin source behind a uniform screen (reducing Equation~\ref{eq:efd} to Equation~\ref{eq:thin}). Unresolved internal structure, multiple polarised components or turbulence on sub-beam scales can still produce a non-zero \emph{effective} $\sigma_{\rm RM}$. The values we report should therefore be read as effective RM dispersions from unresolved Faraday structure and/or line-of-sight fluctuations, not as evidence of resolved RM variations across the source.

We consider five configurations (m1--m5), in which the astrophysical emission is described by one or two EFD components and the instrumental leakage by a Faraday-thin component (constrained near ${\rm RM}\approx0$) or a Burn slab (allowing leakage broadened by ionospheric RM fluctuations):
\begin{itemize}
    \item \textbf{m1:} 1 EFD,
    \item \textbf{m2:} 1 Thin (instrumental) + 1 EFD,
    \item \textbf{m3:} 1 Thin (instrumental) + 2 EFD,
    \item \textbf{m4:} 1 Slab (instrumental) + 1 EFD,
    \item \textbf{m5:} 1 Slab (instrumental) + 2 EFD.
\end{itemize}

\subsection{QU-fitting and Bayesian model selection}
\label{sec:methods}

We follow the QU-fitting and model-selection procedure of \citet{Mondal26}, applying it without modification to all $100$ sources so that the results are directly comparable across the sample. We summarise it here.

The fits are performed on the fractional Stokes spectra, $q(\lambda^2)=Q/I$ and $u(\lambda^2)=U/I$. Normalising by Stokes $I$ removes most of the sensitivity to the absolute flux-density scale and to the Stokes-$I$ model, so model selection is driven by the $\lambda^2$-dependence of $q$ and $u$, i.e.\ by Faraday rotation and depolarisation \citep{OSullivan_2012, OSullivan_2017, Paul_2026}.

We use the same priors as \citet{Mondal26}. The instrumental leakage term is confined near zero RM, with $-3 \leq {\rm RM}_{\rm leak} \leq 1.5~{\rm rad~m^{-2}}$ for the Faraday-thin component and $-6 \leq {\rm RM}_{\rm leak} \leq 3~{\rm rad~m^{-2}}$ for the Burn slab. For the astrophysical components, the RM has a uniform prior over $-1500 \leq {\rm RM} \leq 1500~{\rm rad~m^{-2}}$ and $\sigma_{\rm RM}$ a uniform prior over $0$--$30~{\rm rad~m^{-2}}$. For every component, $0 \leq p_0 \leq 1$ and $0^\circ \leq \psi_0 \leq 180^\circ$. \rev{All priors are uniform and identical for every source and model, so the evidences are directly comparable. The leakage ranges allow for residual ionospheric Faraday rotation after correction, typically a few rad~m$^{-2}$ \citep{Mevius_2018, Van_Eck_2025}. The slab range is wider because it must also absorb broadening by time-variable ionospheric RM, and both ranges are much narrower than $\delta\phi$, so the leakage term cannot absorb astrophysical emission. The astrophysical RM range contains the full catalogue RM range of the sample ($-395$ to $+1197~\mathrm{rad~m^{-2}}$) and extends beyond $\phi_{\rm max}$, so it does not truncate any detectable component. At $\sigma_{\rm RM}=30~\mathrm{rad~m^{-2}}$ a component retains less than $10^{-4}$ of $p_0$ even at the top of the band, so larger values cannot be distinguished from complete depolarisation. The $p_0$ and $\psi_0$ ranges cover the full physical range of the fractional polarisation and one full period of the polarisation angle.}

The fits are carried out with \texttt{RM-Tools} \citep{Purcell_2020, Van_Eck_2026}\rev{, version 1.4.10 \citep{RMTools_v1_4_10}}, which samples the posterior with the nested-sampling algorithm \texttt{MultiNest} \citep{Feroz_2008, Feroz_2009, Feroz_2019} via \texttt{PyMultiNest} \citep{Buchner14}. Alongside the posterior distributions, this yields the Bayesian evidence $Z$ of each model. We compare models using $2\Delta\ln Z = 2(\ln Z_a - \ln Z_b)$ and the scale of \citet{Kass_1995}: values $<2$ are inconclusive, $2$--$6$ positive, $6$--$10$ strong, and $\geq 10$ very strong evidence for the model with higher $Z$. For each source, the preferred model is the one with the highest evidence; where a simpler model lies within $2\Delta\ln Z < 2$ of it, the two are considered indistinguishable.

As independent checks on fit quality, we compute the reduced chi-squared,
\begin{equation}
\chi^2_{\rm red} = \frac{1}{\rm DoF}\sum_{i=1}^{N}\left[\left(\frac{q_i-q_{{\rm model},i}}{\sigma_{q,i}}\right)^2 + \left(\frac{u_i-u_{{\rm model},i}}{\sigma_{u,i}}\right)^2\right],
\end{equation}
where $N$ is the number of channels and ${\rm DoF} = 2N - N_{\rm free}$ for $N_{\rm free}$ free parameters, and the Bayesian information criterion, ${\rm BIC} = N_{\rm free}\ln(2N) - 2\ln\mathcal{L}_{\rm max}$, where $\mathcal{L}_{\rm max}$ is the maximum likelihood.

\section{Results}
\label{sec:results}

We first describe the preferred models and their instrumental and astrophysical components (Section~\ref{sec:fits}), and compare the fitted RMs with the Galactic foreground (Section~\ref{sec:galactic_RM}). We then examine the intrinsic degree of polarisation as a function of spectral index (Section~\ref{sec:p0_alpha}) and the integrated degree of polarisation observed across the band (Section~\ref{sec:pint}). Next we define the polarisation-weighted Faraday properties (Section~\ref{sec:weighted}) and relate the integrated polarisation to the Faraday dispersion (Section~\ref{sec:pint_sigma}). Finally, we describe the broadband depolarisation behaviour and its dependence on spectral index and Faraday dispersion (Section~\ref{sec:beta_vs_alpha_sigmaRM}). The best-fitting parameters of every source are listed in Table~\ref{tab:depol_fits}, and the derived properties in Table~\ref{tab:sources}. Both tables are shown here for the first ten sources only; the complete tables are available \rev{in machine-readable (CSV) form in the online journal}.

\subsection{Model preferences and best-fitting parameters}
\label{sec:fits}

Table~\ref{tab:depol_fits} gives the best-fitting parameters of the preferred model for each source: the intrinsic polarised fraction ($p_0$), RM, Faraday dispersion ($\sigma_{\rm RM}$) and intrinsic polarisation angle ($\psi_0$) of each component, together with $\chi^2_r$, BIC and $2\Delta\ln\mathcal{Z}$. For m2--m5 the first row of each entry is the instrumental leakage component (Faraday-thin or Burn slab), followed by one or two astrophysical EFD components; m1 contains a single EFD and no leakage term (Section~\ref{sec:depolmodels}).

\providecommand{\pv}[2]{$#1\,(#2)$}   
\providecommand{\tc}[3]{\begin{tabular}[t]{@{}c@{}}#1\\#2\\#3\end{tabular}}  
\providecommand{\gapA}{5pt}  
\providecommand{\gapB}{1pt}   
\providecommand{\gapC}{1pt}   
\providecommand{\gapD}{1pt}   
\providecommand{\gapE}{1pt}   
\providecommand{\gapF}{5pt}  
\providecommand{\gapG}{5pt}  
\providecommand{\gapH}{5pt}  

\begin{table*}[!t]
\centering
\footnotesize
\caption{Best-fitting polarisation model parameters for all 100 sources of the
SPICE-RACS DR2 Faraday-complex sample, with $1\sigma$ uncertainties in brackets.
For models m2--m5 the first entry (1) is the instrumental leakage component
(Faraday-thin for m2 and m3, Burn slab for m4 and m5) and the following entries
are the astrophysical EFD components; m1 contains a single EFD component and no
leakage term. Entries marked ``--'' are not part of the best-fitting model.
$\chi^2_{\mathrm{r}}$ and BIC refer to the best-fitting model, and
$2\Delta\ln\mathcal{Z} = 2(\ln\mathcal{Z}_{\mathrm{best}} - \ln\mathcal{Z}_{\mathrm{next}})$
is twice the log Bayes factor of the best-fitting model relative to the
next-best model. \rev{Uncertainties are quoted to two significant figures, and values are rounded to the same decimal place.}
\label{tab:depol_fits}}
\begin{tabular}{@{}l@{\hspace{\gapA}}c@{\hspace{\gapB}}c@{\hspace{\gapC}}c@{\hspace{\gapD}}c@{\hspace{\gapE}}c@{\hspace{\gapF}}c@{\hspace{\gapG}}c@{\hspace{\gapH}}c@{}}
\hline\hline
Source Name & Model & $p_0$(1,2,3) & RM(1,2,3) & $\sigma_{\rm RM}$(1,2,3) & $\psi_0$(1,2,3) & $\chi_r^2$ & BIC & $2\Delta\ln\mathcal{Z}$ \\
 &  & (\%) & (rad\,m$^{-2}$) & (rad\,m$^{-2}$) & (deg) &  &  &  \\
\hline
RACS\_0012+28\_5052 & m3 &
 \tc{\pv{0.24}{0.04}}{\pv{3}{17}}{\pv{0.60}{0.07}} &
 \tc{\pv{-1.0}{1.5}}{\pv{45}{14}}{\pv{-67.2}{1.8}} &
 \tc{--}{\pv{12.8}{5.7}}{\pv{1.7}{1.2}} &
 \tc{\pv{134}{10}}{\pv{73}{59}}{\pv{81}{11}} &
 1.21 & $-648.7$ & 0.3 \\[6pt]
RACS\_0012+28\_5323 & m4 &
 \tc{\pv{0.22}{0.03}}{\pv{3.16}{0.16}}{--} &
 \tc{\pv{2.53}{0.55}}{\pv{-107.04}{0.47}}{--} &
 \tc{--}{\pv{4.73}{0.24}}{--} &
 \tc{\pv{33.4}{5.2}}{\pv{145.9}{2.8}}{--} &
 1.46 & $-598.4$ & 4.5 \\[6pt]
RACS\_0012+28\_5324 & m4 &
 \tc{\pv{0.35}{0.04}}{\pv{0.81}{0.04}}{--} &
 \tc{\pv{2.67}{0.41}}{\pv{-88.5}{1.8}}{--} &
 \tc{--}{\pv{0.33}{0.29}}{--} &
 \tc{\pv{12.3}{3.6}}{\pv{142}{12}}{--} &
 4.60 & $-381.6$ & 3.3 \\[6pt]
RACS\_0230+09\_7130 & m4 &
 \tc{\pv{0.70}{0.03}}{\pv{1.99}{0.09}}{--} &
 \tc{\pv{-5.98}{0.02}}{\pv{73.63}{0.47}}{--} &
 \tc{--}{\pv{3.24}{0.31}}{--} &
 \tc{\pv{83.3}{1.1}}{\pv{24.4}{2.7}}{--} &
 32.27 & $1330.2$ & 190.7 \\[6pt]
RACS\_0230+09\_7132 & m4 &
 \tc{\pv{0.74}{0.13}}{\pv{1.29}{0.35}}{--} &
 \tc{\pv{-5.79}{0.39}}{\pv{-52}{63}}{--} &
 \tc{--}{\pv{4.2}{1.7}}{--} &
 \tc{\pv{67}{11}}{\pv{13}{21}}{--} &
 11.43 & $-37.0$ & 11.4 \\[6pt]
RACS\_0230+09\_7134 & m3 &
 \tc{\pv{0.30}{0.05}}{\pv{3.34}{0.17}}{\pv{3.31}{0.45}} &
 \tc{\pv{-0.9}{1.5}}{\pv{71.13}{0.50}}{\pv{-45.7}{1.4}} &
 \tc{--}{\pv{4.93}{0.24}}{\pv{7.54}{0.47}} &
 \tc{\pv{25}{10}}{\pv{40.8}{2.9}}{\pv{136.4}{7.9}} &
 0.89 & $-626.9$ & 1031.2 \\[6pt]
RACS\_0236+28\_4409 & m3 &
 \tc{\pv{0.23}{0.02}}{\pv{0.81}{0.08}}{\pv{52}{33}} &
 \tc{\pv{0.3}{1.2}}{\pv{-68.35}{0.82}}{\pv{130}{660}} &
 \tc{--}{\pv{3.20}{0.65}}{\pv{22.6}{2.4}} &
 \tc{\pv{41.3}{7.4}}{\pv{173}{87}}{\pv{91}{62}} &
 2.48 & $-662.6$ & 0.9 \\[6pt]
RACS\_0348$-$28\_15782 & m3 &
 \tc{\pv{6.9}{1.1}}{\pv{47.9}{3.4}}{\pv{3.01}{0.45}} &
 \tc{\pv{-1.2}{1.5}}{\pv{32.31}{0.72}}{\pv{-1480}{800}} &
 \tc{--}{\pv{3.54}{0.42}}{\pv{1.2}{1.1}} &
 \tc{\pv{12.2}{9.4}}{\pv{84.3}{4.5}}{\pv{123}{67}} &
 4.94 & $-40.2$ & 42.3 \\[6pt]
RACS\_0420$-$32\_6739 & m3 &
 \tc{\pv{0.36}{0.05}}{\pv{2.73}{0.34}}{\pv{40}{36}} &
 \tc{\pv{-0.1}{1.4}}{\pv{32.1}{1.4}}{\pv{-100}{1200}} &
 \tc{--}{\pv{6.49}{0.43}}{\pv{22.0}{2.8}} &
 \tc{\pv{80}{10}}{\pv{145.6}{7.5}}{\pv{99}{61}} &
 2.33 & $-678.4$ & 3.4 \\[6pt]
RACS\_0432$-$14\_6510 & m4 &
 \tc{\pv{0.52}{0.02}}{\pv{19.41}{0.20}}{--} &
 \tc{\pv{2.95}{0.06}}{\pv{61.63}{0.11}}{--} &
 \tc{--}{\pv{7.66}{0.04}}{--} &
 \tc{\pv{59.0}{1.1}}{\pv{103.59}{0.60}}{--} &
 11.95 & $-8.9$ & 41.0 \\
\hline
\end{tabular}
\\[4pt]
\begin{minipage}{0.96\textwidth}
\footnotesize
\textit{Notes.} Ten sources from the full SPICE-RACS DR2 depolarisation catalogue are shown here for guidance regarding the table format and best-fitting model parameters. Entries marked with ``--'' indicate that the corresponding parameter is not part of the best-fitting model.
$\chi_r^2$ and BIC refer to the best-fitting model.
$2\Delta\ln\mathcal{Z} = 2(\ln\mathcal{Z}_{\rm best}-\ln\mathcal{Z}_{\rm next})$ is twice the log Bayes factor of the best-fitting model relative to the next-best model.
\rev{The complete table for all 100 sources is available in machine-readable (CSV) form in the online journal.}

\end{minipage}
\end{table*}

\paragraph{Instrumental leakage}
The fitted leakage fractions are $\lesssim1.6$~per cent in all sources except RACS\_0348$-$28\_15782 (6.9~per cent), consistent with the expected residual leakage of the ASKAP data \citep{Thomson_2026}. RACS\_0348$-$28\_15782 is also the faintest source in Table~\ref{tab:sources} ($I\approx10$~mJy), and its fitted leakage exceeds the catalogue leakage threshold used in the selection (Section~\ref{sec:quality}), so its fit should be treated with caution. In the m4 fits the leakage RMs cluster in two groups: 19 sources have
${\rm RM}_{\rm inst}\approx+2.1$ to $+3.0~{\rm rad\,m^{-2}}$ and 13 lie between
$-4.5$ and $-6.0~{\rm rad\,m^{-2}}$, the remaining source
(RACS\_2156+18\_5433, $-1.6\pm3.2~{\rm rad\,m^{-2}}$) being unconstrained.
Sources in the same RACS field always share a group, whereas neither group is
confined on the sky, suggesting that the offset is set per observation rather than by a
Faraday screen on the sky. In a few sources with very low polarisation (e.g.\ RACS\_1023$-$41\_6313 and RACS\_1023$-$41\_6315) the leakage amplitude is 80--90~per cent of the fitted astrophysical polarised fraction; their astrophysical components are Faraday thin and lie at large $|{\rm RM}|\approx190~{\rm rad\,m^{-2}}$, where they are separable from the leakage.

\paragraph{Model preference}
The Bayesian evidence discriminates between the tested models in about half
of the sample. Relative to the next-best model, the preferred model is
favoured with very strong evidence ($2\Delta\ln Z\geq10$) in 25 sources,
strong evidence ($6\leq2\Delta\ln Z<10$) in 7 and positive evidence
($2\leq2\Delta\ln Z<6$) in 22, while for the remaining 46 sources
$2\Delta\ln Z<2$; the median is $2\Delta\ln Z=2.6$. The decisive cases are
dominated by the single-EFD slab model: 27 of the 33 m4 fits are preferred
with at least positive evidence. The inconclusive cases in \rev{Table~\ref{tab:depol_fits}}, however, almost never concern the number of
astrophysical components. In 42 of the 46, the preferred and next-best
models differ only in the description of the instrumental leakage, a
Faraday-thin component or a Burn slab, and have the same number of EFD
components and free parameters: 28 are m3/m5 pairs and 14 are m2/m4 pairs.
In these sources the data constrain the astrophysical Faraday structure but
cannot distinguish between the two leakage descriptions, consistent with
the small leakage fractions ($\lesssim1.6$~per cent in all but one source).
Only four inconclusive sources have a next-best model with a different
number of EFD components: in RACS\_0725$-$37\_6588, RACS\_0804$-$41\_6201
and RACS\_1837+09\_4780 the preferred two-EFD model (m3) is
indistinguishable from a single-EFD model (m2 or m4), and in
RACS\_1920+04\_5461 the preferred m4 is indistinguishable from the
two-EFD m5. The division of the sample into single- and two-component
sources is therefore robust to within these four sources. Given evidence
uncertainties of $\sim0.4$ in $\ln Z$, the 15 sources with
$1<2\Delta\ln Z<3$ should be regarded as marginal.

\paragraph{Astrophysical components.}
The sample splits evenly by astrophysical complexity: 50 sources are described by a single EFD component (m1, m2, m4) and 50 by two (m3, m5). Within the limits of our measurements, 26~per cent of the sources are Faraday thin, i.e.\ none of their astrophysical components has $\sigma_{\rm RM}$ detected at $>3\sigma$, while 74~per cent require at least one dispersed component. In 41 of the 50 two-component fits, however, the second EFD is essentially unconstrained: its $\psi_0$ uncertainty ($>45^\circ$) is comparable to the prior width and its RM uncertainty reaches $10^{2}$--$10^{3}~{\rm rad\,m^{-2}}$, with $p_0\sim30$--60~per cent and $\sigma_{\rm RM}\approx17$--$25~{\rm rad\,m^{-2}}$ (see, e.g., RACS\_0236+28\_4409 and RACS\_0420$-$32\_6739 in Table~\ref{tab:depol_fits}). At these dispersions an EFD component is almost completely depolarised across the band (Section~\ref{sec:faraday}), so $p_0$ and $\sigma_{\rm RM}$ are strongly degenerate. These components act as a broad depolarising envelope rather than a measured second Faraday component, and we do not interpret their parameters individually. Only nine sources have two well-constrained EFD components, so for the large majority of the sample the measured astrophysical emission is described by a single, often dispersed, component. The consequences for the derived quantities are discussed in Section~\ref{sec:weighted}.

\paragraph{Quality of the fits}
The preferred models describe the broadband $q(\lambda^2)$ and $u(\lambda^2)$
data with $\chi^2_r$ from 0.89 to 39.0 and a median of 2.5; 36 sources have
$\chi^2_r<2$ and 61 have $\chi^2_r<3$. Part of the excess reflects
underestimated uncertainties: $\chi^2_r$ increases with total intensity
(Spearman $\rho=0.44$, $p\approx10^{-5}$) but not with fractional polarisation,
as expected if flux-proportional systematics (e.g.\ residual calibration or
leakage errors) are not captured by the thermal-noise errors. This does not
account for the whole excess, however. The 21 sources with $\chi^2_r>5$ are
dominated by the single-EFD slab model (15 are m4; median $\chi^2_r=4.3$ for
m4 versus $\approx2.2$ for m3 and m5), suggesting unmodelled structure, such as additional components, that the tested configurations cannot capture.

\paragraph{Components at a common position}
Several groups of catalogue entries lie at a common position and are probably components of the same radio source. In these groups the fitted RMs agree closely, which provides a consistency check on the fits: RACS\_1223$-$64 (${\rm RM}=+488.8,\,+488.0,\,+488.1~{\rm rad\,m^{-2}}$), RACS\_1517$-$55 ($-130.9,\,-131.2,\,-130.8$), RACS\_1023$-$41 ($\approx-111$ for four components), RACS\_0705$-$14 ($+195.9,\,+195.8$) and RACS\_1342$-$60 ($-66.9,\,-68.0,\,-66.9$).

\subsection{Comparison with the Galactic foreground rotation measure}
\label{sec:galactic_RM}

To test how much of the fitted Faraday rotation is due to the Milky Way, we
compared the RM of every astrophysical EFD component (excluding the
instrumental leakage term) with the Galactic foreground RM at the source
position, \rev{${\rm RM}_{\rm Gal}$, from the Bayesian reconstruction of the Galactic Faraday sky by \citet{Hutschenreuter_2022}. This reconstruction infers the Galactic RM and its uncertainty at every position from catalogued RMs of extragalactic sources and pulsars. We take $\sigma_{\rm Gal}$ to be its $1\sigma$ uncertainty at the source position, and count} a component as consistent if
$|{\rm RM}-{\rm RM}_{\rm Gal}|\le\sigma_{\rm Gal}$. As for RACS\_0900$-$28\_7036
in \citet{Mondal26} (${\rm RM}_{\rm Gal}=331.89\pm33.05~{\rm rad\,m^{-2}}$
versus a dominant component at $345.50~{\rm rad\,m^{-2}}$), the principal
rotation of many sources is accounted for by the foreground. At least one
component is consistent in 47 of the 100 sources, and in 41 of them (about
40~per cent of the 99 sources with a well-constrained RM) the matching
component has an RM uncertainty $<10~{\rm rad\,m^{-2}}$, with a median offset
of only $7~{\rm rad\,m^{-2}}$ ($0.4\,\sigma_{\rm Gal}$).

Most of these Galactic-consistent components have large RMs (33 of 41 have
$|{\rm RM}|>100~{\rm rad\,m^{-2}}$, up to $1198~{\rm rad\,m^{-2}}$ for
RACS\_1754$-$23\_4870 against ${\rm RM}_{\rm Gal}=1203\pm48~{\rm rad\,m^{-2}}$),
\rev{so the RMs} of these sources are mainly Galactic, and the source and its
environment contribute at most of order $\sigma_{\rm Gal}$ (median
$18~{\rm rad\,m^{-2}}$). Faraday dispersion is present whether or not the RM
matches (median $\sigma_{\rm RM}=4.2$ versus $5.1~{\rm rad\,m^{-2}}$ for
well-constrained matching and non-matching components), so the
depolarisation of these sources is not caused by an RM offset from the
foreground but requires RM fluctuations of a few ${\rm rad\,m^{-2}}$ across
the beam or source, from small-scale Galactic structure or the source
environment.

The other 72 well-constrained components differ from the Galactic value by
more than $\sigma_{\rm Gal}$ (median offset $47~{\rm rad\,m^{-2}}$, 21 by more
than $100~{\rm rad\,m^{-2}}$), and the remaining 53 sources have no consistent
component. Their residual RM is a candidate tracer of rotation in the source
environment or in intervening material, but is limited by the accuracy of the
\rev{Galactic RM reconstruction, which is smooth on scales set by the density of input RMs and cannot follow small-scale structure, especially} at low latitude: nine of the 12 components offset by more than
$200~{\rm rad\,m^{-2}}$ belong to the five RACS\_1342$-$60 sources
($b\approx1.7^{\circ}$), for which ${\rm RM}_{\rm Gal}\approx-620$ to
$-691~{\rm rad\,m^{-2}}$ against fitted RMs of $-68$ to
$+189~{\rm rad\,m^{-2}}$. These offsets are more likely to reflect small-scale
Galactic structure unresolved by the Galactic RM reconstruction than rotation at the sources
themselves.

The latitude dependence of the RMs supports this picture. The catalogue RMs
are strongly anti-correlated with $|b|$ (Spearman $\rho=-0.56$,
$p\approx6\times10^{-9}$), as expected from the longer path length through the
Galactic disc at low latitude, but after subtracting ${\rm RM}_{\rm Gal}$ the
residual shows no significant latitude dependence ($\rho=-0.12$, $p=0.24$):
the latitude trend is carried by the Galactic foreground, which the Galactic RM reconstruction
reproduces well in bulk. The match fraction nonetheless depends on latitude:
43 of the 77 sources at $|b|\le20^{\circ}$ have a component within
$\sigma_{\rm Gal}$, compared with 4 of the 23 at higher latitude (Fisher
$p=0.002$). This mainly reflects the smaller map uncertainty away from the
plane (median $\sigma_{\rm Gal}=6$ versus $22~{\rm rad\,m^{-2}}$). With a fixed
tolerance of $20~{\rm rad\,m^{-2}}$ the fractions are similar (43 and
52~per cent), so high-latitude sources are not further from the foreground
in absolute terms, but their residuals of a few tens of ${\rm rad\,m^{-2}}$
(median $2.8\,\sigma_{\rm Gal}$) are resolved rather than hidden within the
uncertainties. These sources are the cleanest candidates for Faraday rotation
associated with the sources or their environments, whereas the most extreme
$|{\rm RM}|$ values, such as that of RACS\_1754$-$23\_4870, are most
plausibly Galactic.

At first sight, the fact that nearly half of the sources have a component
consistent with ${\rm RM}_{\rm Gal}$ appears at odds with our selection on a
significant RM excess (Section~\ref{sec:rmcriteria}). The two tests differ,
however: $\Delta{\rm RM}$ is measured relative to the nearest-neighbour RM
ensemble using the catalogue RM uncertainties, whereas here fitted component
RMs are compared with a smoothed Galactic RM reconstruction whose uncertainties
are much larger at low latitude. A source can thus have a highly significant
excess relative to its neighbours while remaining within $\sigma_{\rm Gal}$ of
the Galactic RM reconstruction, particularly near the plane where most of our sample lies.

\subsection{Intrinsic polarisation and spectral index}
\label{sec:p0_alpha}

\begin{figure}
\centering
\includegraphics[width=\columnwidth]{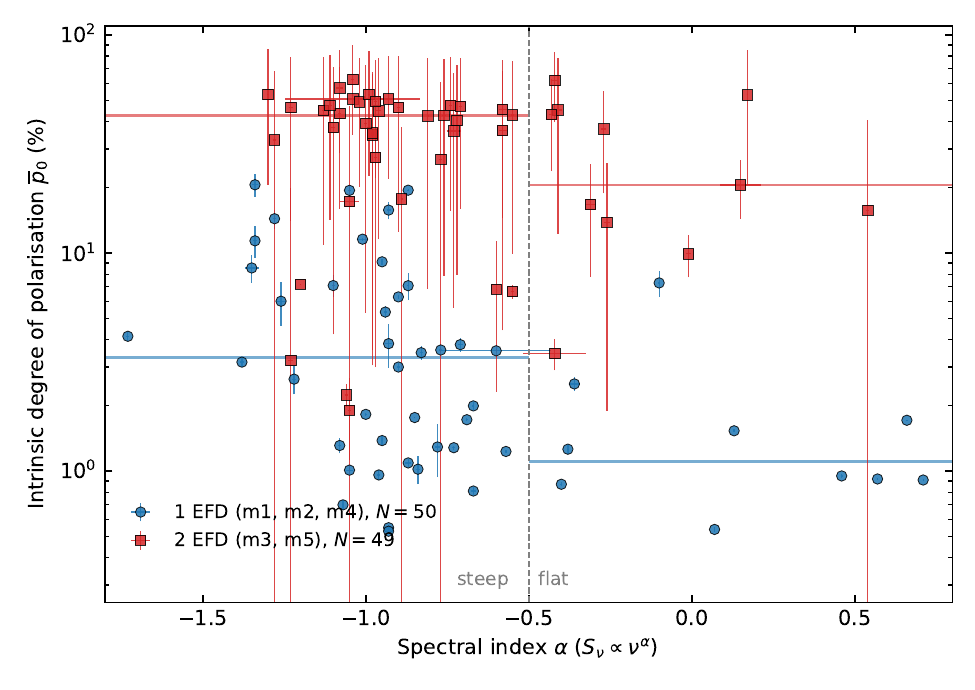}
\caption{Weighted intrinsic degree of polarisation $\overline{p}_0$ versus
total-intensity spectral index $\alpha$ for sources best described by one
astrophysical EFD component (blue circles; m1, m2, m4) and two components
(red squares; m3, m5). The dashed vertical line marks the flat/steep boundary
at $\alpha=-0.5$; horizontal lines show the median $\overline{p}_0$ of each
group on either side of it.}
\label{fig:p0_alpha}
\end{figure}

Figure~\ref{fig:p0_alpha} shows the weighted intrinsic degree of polarisation,
$\overline{p}_0$, against the total-intensity spectral index $\alpha$
($S_\nu\propto\nu^{\alpha}$) for 99 sources, separating sources whose
preferred model has one astrophysical EFD component (m1, m2, m4; $N=50$) from
those with two (m3, m5; $N=49$). RACS\_1710$-$32\_4610 is excluded because it
lacks a reliable spectral index. Adopting $\alpha=-0.5$ as the boundary, the
median $\overline{p}_0$ is 7.3 per cent for the 21 flat-spectrum sources and
10.2 per cent for the 78 steep-spectrum sources, a difference that is not
significant (Mann--Whitney $p=0.22$).

The number of astrophysical components has a much stronger effect than the
spectral class. Two-EFD sources have a median $\overline{p}_0$ of 20.5 per
cent (flat) and 42.6 per cent (steep), roughly an order of magnitude above the
1.1 and 3.3 per cent of one-EFD sources. Since both spectral classes contain a
similar mix of one- and two-EFD sources, pooling them conceals this
separation. Within the one-EFD population, flat-spectrum sources are
significantly less polarised (Mann--Whitney $p=0.02$), and $\overline{p}_0$
decreases with increasing $\alpha$ (Spearman $\rho=-0.46$, $p<0.01$). 
\rev{This would be expected if the
flat-spectrum emission is compact and core-dominated, with a less ordered
field. The catalogue angular sizes give only weak support: five of the ten
flat-spectrum, single-EFD sources are unresolved (zero deconvolved major
axis; median $1.8''$), compared with 11 of the 40 steep-spectrum,
single-EFD sources (median $4.2''$; Fisher $p=0.26$, Mann--Whitney $p=0.10$). Without redshifts for most of these sources, we cannot convert the angular sizes to linear sizes.} No significant trend is found for the two-EFD sources ($\rho=-0.16$, $p=0.28$). Many of the highest two-EFD values
($\overline{p}_0\gtrsim40$ per cent) carry uncertainties comparable to the
values themselves, reflecting weakly constrained, partially degenerate
components, so their absolute level should be treated with caution.

\subsection{Integrated degree of polarisation}
\label{sec:pint}

To compare the intrinsic polarisation with what is observed across the band,
we evaluate the best-fitting astrophysical model at the reference wavelength
$\lambda_0$ of each source's Stokes~$I$ fit ($\nu_0\approx933$~MHz,
$\lambda_0^2\approx0.10~{\rm m^2}$):
\begin{equation}
p_{\rm int}=\left|\sum_{i=1}^{N_{\rm EFD}}p_{0,i}\,
e^{2{\rm i}(\psi_{0,i}+{\rm RM}_i\lambda_0^2)}\,
e^{-2\sigma_{{\rm RM},i}^2\lambda_0^4}\right|,
\label{eq:pint}
\end{equation}
where the sum runs over the Faraday-thick components only and the
instrumental leakage term is excluded. 

We define the total intrinsic degree of polarisation of each source as
\begin{equation}
p_{0,{\rm tot}}=\sum_{i=1}^{N_{\rm EFD}}p_{0,i},
\label{eq:p0tot}
\end{equation}
where $p_{0,i}$ is the fitted intrinsic fractional polarisation of the $i$th
Faraday-thick component at $\lambda^2=0$, as a fraction of the total
Stokes~$I$. For one-EFD models (m1, m2, m4) this is the single component's
$p_0$. For two-EFD models (m3, m5) it is the scalar sum $p_{0,1}+p_{0,2}$,
which ignores the components' relative polarisation angles and so gives the
polarisation the source would have if its components were aligned and free
of Faraday depolarisation. Equation~(\ref{eq:pint}), in contrast, includes
both Faraday dispersion within each component and vector cancellation
between components, so that $p_{0,{\rm tot}}\geq p_{\rm int}$. The model values
of $p_{\rm int}$ agree closely with the SPICE-RACS catalogue fractional
polarisation for the 93 sources where the latter is available (Spearman
$\rho=0.97$), with medians of 1.3 and 1.5 per cent, respectively.

The integrated polarisation is uniformly low: one-EFD and two-EFD sources have
median $p_{\rm int}$ of 1.0 and 1.6 per cent, and flat- and steep-spectrum
sources 1.5 and 1.2 per cent. The difference between the two groups in
$p_{0,{\rm tot}}$ (Section~\ref{sec:p0_alpha}) therefore does not appear in the
observed polarisation. We quantify this with the depolarisation ratio
${\rm DP}=p_{\rm int}/p_{0,{\rm tot}}$, whose median is 0.66 for one-EFD
sources but 0.05 for two-EFD sources. In most two-EFD fits, two strongly
polarised components nearly cancel at the observed wavelengths. Such
solutions are weakly constrained, since the data determine the net
polarisation much better than the individual amplitudes, and the large
$p_{0,i}$ of these components should therefore be regarded as upper
estimates rather than evidence for intrinsically highly ordered fields.

\rev{Several properties of the sample favour low observed polarisation. First, the selection on Faraday complexity favours sources that are depolarised within the beam. Second, 73 sources are blended and 29 have zero deconvolved size, so unresolved components with different polarisation angles partly cancel. Third, 77 sources lie at $|b|<20^\circ$, where small-scale Galactic RM structure adds depolarisation within the beam (Section~\ref{sec:galactic_RM}). Finally, flat-spectrum sources have intrinsically low $p_0$ (Section~\ref{sec:pint_sigma}).}

\subsection{Polarisation-weighted Faraday properties}
\label{sec:weighted}

To compare sources with different numbers of components we define polarised-intensity-weighted quantities over the $N_{\rm A}$ astrophysical EFD components ($N_{\rm A}=1$ or 2), excluding the instrumental term, which is tabulated separately (Section~\ref{sec:fits}). The total intrinsic polarised fraction is
\begin{equation}
  \sum P_0 \equiv \sum_{j=1}^{N_{\rm A}} p_{0,j},\qquad
  \delta\!\Big(\sum P_0\Big)=\sqrt{\sum_{j=1}^{N_{\rm A}}\delta p_{0,j}^{2}},
  \label{eq:sumP0}
\end{equation}
and, for $X_j\in\{{\rm RM}_j,\ \sigma_{{\rm RM},j}\}$, the weighted value is
\begin{equation}
  X_{\rm wtd}=\frac{\sum_{j=1}^{N_{\rm A}} p_{0,j}\,X_j}{\sum_{j=1}^{N_{\rm A}} p_{0,j}} .
  \label{eq:wtd}
\end{equation}
Propagating the uncertainties on the parameters and on the weights, assumed independent, gives
\begin{equation}
  \delta X_{\rm wtd}=\frac{1}{\sum_k p_{0,k}}
  \sqrt{\sum_{j=1}^{N_{\rm A}}\Big[p_{0,j}^{2}\,\delta X_j^{2}
  +\big(X_j-X_{\rm wtd}\big)^{2}\,\delta p_{0,j}^{2}\Big]},
  \label{eq:wtd_err}
\end{equation}
which follows from $\partial X_{\rm wtd}/\partial X_j=p_{0,j}/\sum_k p_{0,k}$ and $\partial X_{\rm wtd}/\partial p_{0,j}=(X_j-X_{\rm wtd})/\sum_k p_{0,k}$. The first term is the usual error on a weighted mean; the second propagates the uncertainty on the weights and dominates when $p_{0,j}$ is poorly constrained, as for the unconstrained second EFDs described in Section~\ref{sec:fits}.

We also measure a model-independent depolarisation slope $\beta$ by fitting a power law $p\propto(\lambda^{2})^{\beta}$ to the fractional polarisation spectrum of each source, where $\beta<0$ indicates depolarisation and $\beta>0$ re-polarisation towards long wavelengths. Table~\ref{tab:sources} lists, for each source, the Galactic coordinates, Stokes~$I$ flux density, spectral index $\alpha$, $\sum P_0$ (Equation~\ref{eq:sumP0}), ${\rm RM}_{\rm wtd}$ and $\sigma_{\rm RM,wtd}$ (Equations~\ref{eq:wtd} and \ref{eq:wtd_err}) and $\beta$.

\begin{table*}[!t]
\centering
\footnotesize
\setlength{\tabcolsep}{4pt}
\caption{Basic depolarisation properties of the analysed sources.
$\sum P_0$, RM$_{\rm wtd}$ and $\sigma_{\rm RM,wtd}$ are the total intrinsic
polarised fraction and the polarisation-weighted RM and Faraday dispersion
(Section~\ref{sec:weighted}), and $\beta$ is the depolarisation slope; $1\sigma$
uncertainties are given in brackets.\label{tab:sources}}
\begin{tabular}{lcccccccc}
\hline\hline
Cat.\ ID & $l$ & $b$ & $I$ & $\alpha$ & $\sum P_0$ & RM$_{\rm wtd}$ & $\sigma_{\rm RM,wtd}$ & $\beta$ \\
 & (deg) & (deg) & (Jy) & & (\%) & (rad\,m$^{-2}$) & (rad\,m$^{-2}$) & \\
\hline
RACS\_0012+28\_5052 & 112.37 & $-35.03$ & \pv{0.26}{0.02} & \pv{-1.23}{0.01} & \pv{3}{17} & \pv{20}{110} & \pv{11}{12} & \pv{0.14}{0.21} \\
RACS\_0012+28\_5323 & 112.32 & $-33.99$ & \pv{0.49}{0.03} & \pv{-1.38}{0.01} & \pv{3.16}{0.16} & \pv{-107.04}{0.47} & \pv{4.73}{0.24} & \pv{-0.23}{0.09} \\
RACS\_0012+28\_5324 & 112.32 & $-33.98$ & \pv{0.45}{0.03} & \pv{-0.67}{0.01} & \pv{0.81}{0.04} & \pv{-88.5}{1.8} & \pv{0.33}{0.29} & \pv{2.03}{0.22} \\
RACS\_0230+09\_7130 & 159.71 & $-46.91$ & \pv{0.55}{0.03} & \pv{-0.67}{0.003} & \pv{1.99}{0.09} & \pv{73.63}{0.47} & \pv{3.24}{0.31} & \pv{0.06}{0.07} \\
RACS\_0230+09\_7132 & 159.71 & $-46.91$ & \pv{0.10}{0.01} & \pv{-0.78}{0.01} & \pv{1.29}{0.35} & \pv{-52}{63} & \pv{4.2}{1.7} & \pv{0.38}{0.18} \\
RACS\_0230+09\_7134 & 159.71 & $-46.91$ & \pv{0.11}{0.01} & \pv{-0.55}{0.004} & \pv{6.65}{0.48} & \pv{13.0}{4.3} & \pv{6.23}{0.28} & \pv{-0.09}{0.08} \\
RACS\_0236+28\_4409 & 150.26 & $-29.72$ & \pv{1.08}{0.07} & \pv{-1.30}{0.003} & \pv{53}{33} & \pv{130}{650} & \pv{22.3}{2.3} & \pv{0.03}{0.13} \\
RACS\_0348$-$28\_15782 & 224.60 & $-50.28$ & \pv{0.01}{0.01} & \pv{-1.04}{0.21} & \pv{50.9}{3.5} & \pv{-57}{49} & \pv{3.40}{0.40} & \pv{0.27}{0.06} \\
RACS\_0420$-$32\_6739 & 234.07 & $-44.37$ & \pv{1.38}{0.08} & \pv{-0.81}{0.003} & \pv{42}{36} & \pv{-100}{1100} & \pv{21.0}{2.7} & \pv{-2.30}{0.11} \\
RACS\_0432$-$14\_6510 & 209.56 & $-36.30$ & \pv{0.97}{0.06} & \pv{-0.87}{0.003} & \pv{19.41}{0.20} & \pv{61.63}{0.11} & \pv{7.66}{0.04} & \pv{-1.90}{0.02} \\
\hline
\end{tabular}
\\[4pt]
\begin{minipage}{0.96\textwidth}
\footnotesize
\textit{Notes.} Ten sources from the full SPICE-RACS DR2 depolarisation
catalogue are shown here for guidance regarding the table format and
derived properties. \rev{The complete table for all 100 sources is available in machine-readable (CSV) form in the online journal. Uncertainties are quoted to two significant figures, and values are rounded to the same decimal place.}
\end{minipage}
\end{table*}

The sample is predominantly steep-spectrum, with median $\alpha=-0.90$ (range
$-1.73$ to $+0.71$); with the division at $\alpha=-0.5$ adopted throughout
this paper, 21 sources are flat-spectrum and 78 steep-spectrum, one source
lacking a reliable spectral index. The median $\sum P_0$ is 8.8~per cent for
the full sample, but this is inflated by the unconstrained components
identified in Section~\ref{sec:fits}: for the 59 sources without one it is
3.4~per cent (compare, e.g., RACS\_0236+28\_4409 and RACS\_0420$-$32\_6739,
with $\sum P_0=53.3$ and 42.5~per cent in Table~\ref{tab:sources}). The median
${\rm RM}_{\rm wtd}$ is $22~{\rm rad\,m^{-2}}$, spanning $-225$ to
$+847~{\rm rad\,m^{-2}}$; 44 sources have $|{\rm RM}_{\rm wtd}|>100~{\rm rad\,m^{-2}}$
and eight exceed $300~{\rm rad\,m^{-2}}$. The median $\sigma_{\rm RM,wtd}$ is
$9.9~{\rm rad\,m^{-2}}$ (4.6 for the well-constrained subset), with 18
sources below $1~{\rm rad\,m^{-2}}$ and 35 above $15~{\rm rad\,m^{-2}}$, 32 of
the latter hosting unconstrained components. For such sources the weighted
quantities and their errors (Equation~\ref{eq:wtd_err}) are dominated by the
poorly constrained component (e.g.\ RACS\_0420$-$32\_6739, with an
${\rm RM}_{\rm wtd}$ uncertainty of $\approx10^{3}~{\rm rad\,m^{-2}}$) and should
be treated with caution.

The depolarisation slope has a median $\beta=-0.35$ (range $-4.12$ to $+3.06$); 65 sources depolarise towards long wavelengths ($\beta<0$), 32 with $\beta<-1$ and 14 with $\beta<-2$, while the remaining 35 re-polarise. We relate $\beta$ to the Faraday dispersion and spectral index in Section~\ref{sec:beta_vs_alpha_sigmaRM}.

\subsection{Integrated polarisation and Faraday dispersion}
\label{sec:pint_sigma}

\begin{figure*}
\centering
\includegraphics[width=\textwidth]{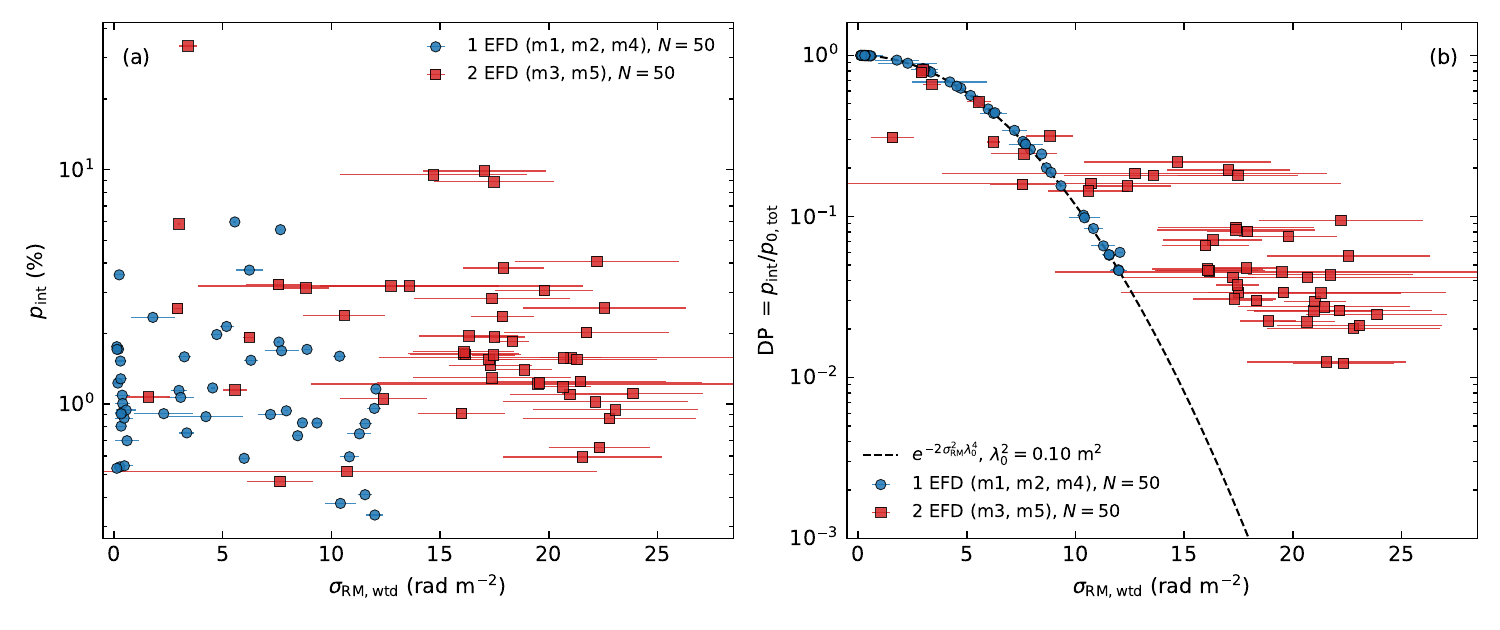}
\caption{(a) Integrated degree of polarisation $p_{\rm int}$ and (b)
depolarisation ratio ${\rm DP}=p_{\rm int}/p_{0,{\rm tot}}$ versus the
polarisation-weighted Faraday dispersion $\sigma_{\rm RM,wtd}$ for sources
best described by one (blue circles; m1, m2, m4) and two (red squares; m3,
m5) EFD components. The dashed line in (b) shows
$e^{-2\sigma_{\rm RM}^2\lambda_0^4}$ for a single EFD component at
$\lambda_0^2=0.10~{\rm m^2}$.}
\label{fig:pint_sigma}
\end{figure*}

Figure~\ref{fig:pint_sigma} compares $p_{\rm int}$
(equation~\ref{eq:pint}) with the polarisation-weighted Faraday dispersion,
$\sigma_{\rm RM,wtd}$, for sources with one and two EFD components. The
observed polarisation depends only weakly on the dispersion. For one-EFD
sources there is no significant correlation (Spearman $\rho=-0.19$,
$p=0.18$), with median $p_{\rm int}\approx1$ per cent at
$\sigma_{\rm RM,wtd}<5~{\rm rad\,m^{-2}}$ and 0.7--1.6 per cent at
10--15~${\rm rad\,m^{-2}}$. Two-EFD sources show a weak, marginal
anticorrelation ($\rho=-0.29$, $p=0.04$). The catalogue fractional
polarisation gives consistent results ($\rho=-0.10$ and $-0.28$), so the lack
of a trend is not an artefact of the models.

\rev{Although the observed polarisation hardly changes with $\sigma_{\rm RM,wtd}$, the fitted intrinsic polarisation $p_0$ rises steeply with it} ($\rho=0.79$, $p\approx10^{-12}$
and $\rho=0.64$, $p\approx10^{-7}$ for one- and two-EFD sources). \rev{This is a degeneracy in the fit rather than a physical correlation.} At
$\lambda_0^2\approx0.10~{\rm m^2}$ a component with
$\sigma_{\rm RM}=10~{\rm rad\,m^{-2}}$ is already depolarised by a factor of
$\approx7$, and the fits reproduce the observed level by increasing $p_0$
together with $\sigma_{\rm RM}$. Within our band the data therefore constrain
the depolarised product $p_0\,e^{-2\sigma_{\rm RM}^2\lambda^4}$ much better
than either parameter alone, and large $\sigma_{\rm RM}$ is robust only where
$p(\lambda^2)$ shows measurable curvature across the band.

For one-EFD sources the depolarisation ratio is
${\rm DP}=e^{-2\sigma_{\rm RM}^2\lambda_0^4}$ by construction, and these sources
lie on this relation in Fig.~\ref{fig:pint_sigma}(b). The two-EFD sources, by
contrast, depart from it. Most have $\sigma_{\rm RM,wtd}=15$--$25~{\rm rad\,m^{-2}}$,
beyond the $\approx12~{\rm rad\,m^{-2}}$ reached by one-EFD sources, yet
${\rm DP}\approx0.01$--0.1, far above the $\lesssim10^{-3}$ expected for a
single component of that dispersion. In these sources the $p_0$-weighted
dispersion is dominated by a strongly polarised, highly dispersed component
that contributes little at the observed wavelengths, while the detected
signal arises mainly from the less dispersed component. For two-EFD sources,
$\sigma_{\rm RM,wtd}$ therefore characterises the model more than the observed
emission.

Flat-spectrum sources fitted with a single EFD component have uniformly low
intrinsic polarisation. The ten such sources have $p_0\leq7.3$ per cent
(median 1.1 per cent) and negligible Faraday dispersion (median
$\sigma_{\rm RM}=0.4~{\rm rad\,m^{-2}}$), so their low polarisation is intrinsic
rather than caused by depolarisation. This is consistent with emission from
compact, synchrotron self-absorbed regions, where optical-depth effects limit
the intrinsic degree of polarisation to $\lesssim10$ per cent, as found at
1.4~GHz by \citet{OSullivan_2017}.

\subsection{Broadband polarisation behaviour}
\label{sec:beta_vs_alpha_sigmaRM}

Following \citet[][hereafter FGC14]{Farnes_2014} and \citet[][hereafter S17]{OSullivan_2017}, we use the depolarisation slope $\beta$ (Section~\ref{sec:weighted}; Table~\ref{tab:sources}) to characterise the wavelength dependence of the fractional polarisation. FGC14 and S17 fit $p\propto\lambda^{\beta}$, so their slopes are twice ours for the same spectrum; the signs, and hence the depolarising and re-polarising fractions compared below, are unaffected.

Of our sources, 35~per cent re-polarise ($\beta>0$), a notably higher fraction than the 21--23~per cent found by FGC14 and S17. This is expected: unlike their flux-limited, largely unbiased samples, our sample was explicitly selected for Faraday complexity and is therefore biased towards sources with magneto-ionic structure capable of producing non-monotonic $p(\lambda^2)$.

\rev{Re-polarisation, a fractional polarisation that rises towards longer wavelengths ($\beta>0$), cannot arise from a single Faraday-thin or single EFD component, for which $p$ is constant or falls monotonically with $\lambda^2$. It is expected when the beam contains two or more polarised components with different RMs. Their polarisation vectors then rotate at different rates, and $p(\lambda^2)$ oscillates with a period $\pi/\Delta{\rm RM}$ in $\lambda^2$. Across our band ($\Delta\lambda^2\approx0.065~\mathrm{m^2}$) the oscillation completes half a cycle for $\Delta{\rm RM}\gtrsim24~\mathrm{rad~m^{-2}}$. This is well below $\delta\phi$, so such components are not resolved by RM synthesis but can still produce a rising $p(\lambda^2)$. Internal Faraday rotation in a uniform slab gives a similar effect beyond the first minimum of its sinc response \citep{Burn_1966, Sokoloff_1998}. Even a weak leakage term can do the same, because at our median $p$ of about 1.5~per cent a residual leakage of $\lesssim1.6$~per cent is comparable to the astrophysical signal. Re-polarisation is therefore expected mainly in compact sources containing a few unresolved, weakly dispersed components (e.g.\ a core plus jet knots or hotspots), in which no strong $\sigma_{\rm RM}$ damps the oscillation. This is in line with its higher incidence in flat-spectrum sources (FGC14; S17) and with our finding that it is concentrated in Faraday-thin sources (Section~\ref{sec:beta_vs_alpha_sigmaRM2}).}

\subsubsection{\texorpdfstring{$\beta$}{beta} versus spectral index}

\begin{figure}
    \centering
    \includegraphics[width=\columnwidth]{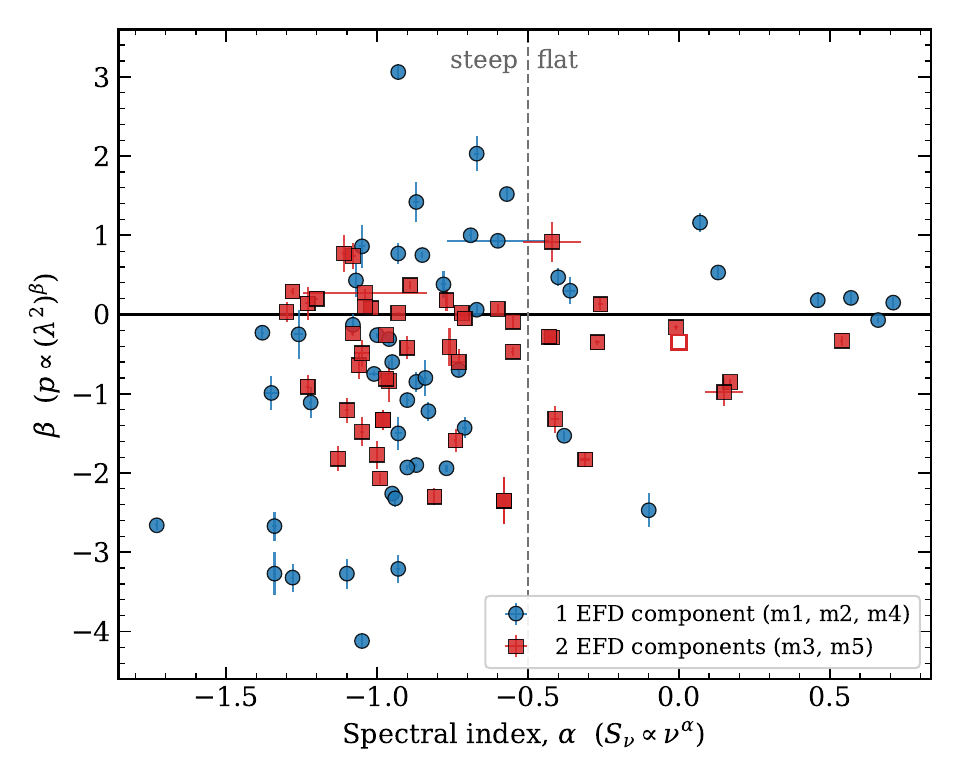}
    \caption{\rev{Depolarisation} slope $\beta$ versus in-band spectral
    index $\alpha$ for the 100 sources in our sample, colour-coded by
    the number of astrophysical EFD components in the preferred QU
    model (\rev{blue circles}: one component; \rev{red squares}: two components). The dashed
    line marks the flat/steep spectral boundary at $\alpha=-0.5$; the
    solid horizontal line marks $\beta=0$, separating depolarising
    ($\beta<0$) from re-polarising ($\beta>0$) sources. \rev{The open square marks RACS\_1710$-$32\_4610, which lacks a reliable spectral index and is plotted at $\alpha=0$.}}
    \label{fig:beta_vs_alpha}
\end{figure}

Figure~\ref{fig:beta_vs_alpha} shows $\beta$ against the in-band spectral index $\alpha$, colour-coded by the number of astrophysical EFD components in the preferred model (Section~\ref{sec:fits}). Twenty-two per cent of our sample are flat-spectrum sources ($\alpha\geq-0.5$), in good agreement with the 22~per cent found by S17 and lower than the $\sim35$~per cent in FGC14, consistent with S17's explanation that the inclusion of high-frequency ($20$~GHz) data in FGC14 boosts the flat-spectrum fraction.

As in S17, flat-spectrum sources re-polarise more often than steep-spectrum sources: 41~per cent of flat-spectrum sources have $\beta > 0$, compared with 33~per cent of steep-spectrum sources, and the median slopes are $\beta_{\rm med}=-0.22$ and $-0.54$, respectively. A KS test does not indicate a statistically significant difference between the two $\beta$ distributions ($D=0.28$, $p=0.11$), although the samples are modest ($N=22$ flat, $N=78$ steep) and a larger flat-spectrum sample would be needed to confirm the trend. If real, it is consistent with flat-spectrum sources being dominated by compact, self-absorbed emission regions (cores or young jet components) that sample a smaller volume of magneto-ionic medium within the beam than the extended lobe emission that dominates the steep-spectrum sources, and hence suffer weaker beam depolarisation.

\subsubsection{\texorpdfstring{$\beta$}{beta} versus \texorpdfstring{$\sigma_{\rm RM,wtd}$}{sigma(RM,wtd)}}
\label{sec:beta_vs_alpha_sigmaRM2}

\begin{figure}
    \centering
    \includegraphics[width=\columnwidth]{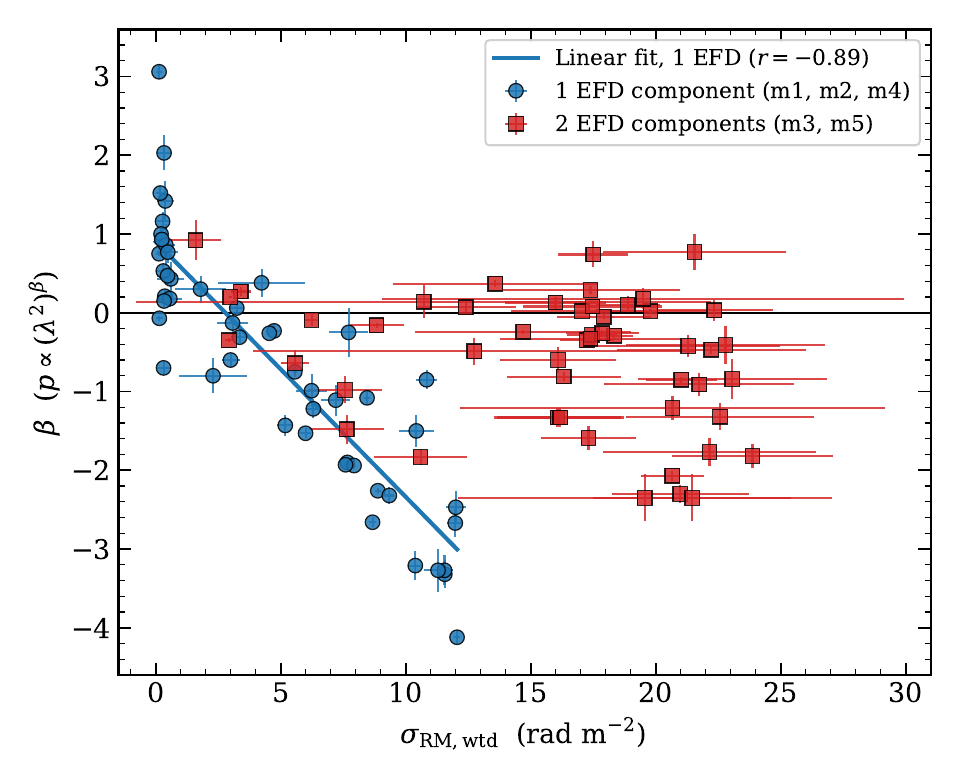}
    \caption{\rev{Depolarisation} slope $\beta$ versus weighted RM
    dispersion $\sigma_{\rm RM,wtd}$, \rev{with colours and markers} as in
    Fig.~\ref{fig:beta_vs_alpha}. The solid blue line is the
    best-fitting linear relation for the single-EFD subsample only
    ($r=-0.89$); the horizontal black line marks $\beta=0$. Two-EFD
    sources depart from the single-EFD relation, clustering near
    $\beta\approx0$ even at large $\sigma_{\rm RM,wtd}$, largely because
    their $\sigma_{\rm RM,wtd}$ is dominated by unconstrained second
    components (Section~\ref{sec:fits}).}
    \label{fig:beta_vs_sigmaRM}
\end{figure}

Figure~\ref{fig:beta_vs_sigmaRM} shows $\beta$ against $\sigma_{\rm RM,wtd}$. Across the full sample the two are anti-correlated (Spearman $\rho=-0.43$), and the Faraday-thin sources have a median $\beta=+0.45$ (21 of 26 positive) versus $-0.78$ for the dispersed sources (60 of 74 negative). For the 50 single-EFD sources the relation is tight (Pearson $r=-0.89$, $p=2.6\times10^{-18}$; Spearman $\rho=-0.90$, $p=2.8\times10^{-19}$), and the five steepest slopes ($\beta=-3.2$ to $-4.1$; RACS\_0636$-$28\_5532, RACS\_1050$-$41\_8104, RACS\_2100+28\_4040, RACS\_2156+18\_5433 and RACS\_0918+09\_6697) all belong to single-EFD sources with $\sigma_{\rm RM}\approx10$--$12~{\rm rad\,m^{-2}}$.

This relation is expected for a single dispersed component. From Equation~\ref{eq:efd}, ${\rm d}\ln p/{\rm d}\ln\lambda^2=-4\sigma_{\rm RM}^2\lambda^4$, so over our band $\beta\approx-4\sigma_{\rm RM}^2\langle\lambda^4\rangle\approx-0.05\,\sigma_{\rm RM}^2$, i.e.\ $\beta\approx-5$ for $\sigma_{\rm RM}=10~{\rm rad\,m^{-2}}$, of the same order as the steepest observed slopes once the flattening by the leakage term and the noise floor at long wavelengths are taken into account. The tight relation therefore shows that the model-independent slope and the QU-fitted dispersion give a consistent description of the depolarisation, and that for these sources the depolarisation rate is set by an effective Gaussian dispersion of Faraday depths within the beam. Because $\beta$ and $\sigma_{\rm RM}$ are derived from the same spectra, however, and every astrophysical component in our model set is an EFD (Section~\ref{sec:depolmodels}), the relation does not by itself establish whether this dispersion is external or internal to the source. S17 found the same sign for their equivalent single-component subsample (cc$=-0.6$, $p=10^{-5}$); our tighter relation is likely to reflect, at least in part, that both of our quantities come from the same narrow band.

The 50 two-EFD sources depart clearly from this relation. They span a wider range of $\sigma_{\rm RM,wtd}$ (up to $\sim24~{\rm rad\,m^{-2}}$, compared with $\sim12~{\rm rad\,m^{-2}}$ for the single-EFD sources) but show only a weak anti-correlation (Pearson $r=-0.31$, $p=0.03$), with $\beta$ clustering near zero across the full $\sigma_{\rm RM,wtd}$ range. Much of this departure is caused by the unconstrained second components (Section~\ref{sec:fits}): with $\sigma_{\rm RM}\approx17$--$25~{\rm rad\,m^{-2}}$ and $p_0\sim30$--60~per cent they dominate the $p_0$-weighted $\sigma_{\rm RM,wtd}$ while contributing little polarised emission within the band, so $\sigma_{\rm RM,wtd}$ overestimates the dispersion of the emission that actually sets $\beta$. \rev{This mechanism applies only to the nine sources with two well-constrained EFD components (Section~\ref{sec:fits}), of which three have
$\beta>0$ (RACS\_0725$-$37\_5758, RACS\_1223$-$64\_7736 and
RACS\_1342$-$60\_5957, the first consistent with $\beta=0$ within $1.2\sigma$); the other six depolarise ($\beta=-0.09$ to $-1.83$). This fraction (3 of 9) is similar to that of the full sample (35~per cent), consistent with component multiplicity not being a strong predictor of $\beta$ (see below). In these sources, two polarisation vectors rotating at different rates can produce beating in $p(\lambda^2)$ that partly cancels, or reverses, the depolarisation expected from $\sigma_{\rm RM,wtd}$ alone. This is the mechanism proposed by FGC14 and S17 for the $\beta>0$ population. It does not apply to the other 41 two-EFD fits, whose second component is essentially depolarised across the band.} 
Component multiplicity alone, however, is not a strong predictor of $\beta$ in our sample: the median $\beta$ of two-EFD sources ($-0.35$) is only slightly less negative than that of single-EFD sources ($-0.45$), and a KS test finds no significant difference ($D=0.22$, $p=0.18$). 

Re-polarisation is instead concentrated among the Faraday-thin sources, which account for 21 of the 35 sources with $\beta>0$ (up to $\beta=+3.1$ for RACS\_1824$-$32\_6361; see also RACS\_0012+28\_5324 in Table~\ref{tab:sources}, $\beta=+2.03$). A single EFD component cannot produce a polarised fraction that rises with wavelength, so in our models this behaviour must arise from interference between components with different RMs, either two astrophysical components or an astrophysical component and the leakage term. 

Taken together, Figs.~\ref{fig:beta_vs_alpha} and \ref{fig:beta_vs_sigmaRM} indicate that (i) for sources with a single dominant component, the depolarisation rate is set by the effective Faraday dispersion within the beam, and (ii) re-polarisation requires interference between at least two polarised components with different RMs, is concentrated in the Faraday-thin sources, and is not significantly more common in sources with two fitted astrophysical components. The elevated $\beta>0$ fraction relative to FGC14 and S17 (35 versus 21--23~per cent) is consistent with our pre-selection for Faraday complexity, which favours sightlines on which more than one polarised component contributes.

\section{Redshift and Luminosity Dependence of the Faraday Dispersion}
\label{sec:redepol}

To explore whether Faraday depolarisation depends on cosmic epoch or radio luminosity, we examined the rest-frame Faraday dispersion as a function of redshift and luminosity. A Faraday-dispersing medium at the source redshift $z$ produces an observed RM, and hence an observed $\sigma_{\rm RM}$, reduced by a factor $(1+z)^{-2}$ relative to its rest-frame value, so we define
\begin{equation}
    \sigma_{\rm RM,rest} = \sigma_{\rm RM,wtd}\,(1+z)^{2}.
    \label{eq:sigmaRMrest}
\end{equation}
This correction is appropriate only if the dispersion arises at the source. For dispersion produced in the Milky Way, which contributes substantially along many of our sightlines (Section~\ref{sec:galactic_RM}), or in intervening material, it over-corrects, and because the factor $(1+z)^2$ increases with redshift, a redshift-independent foreground dispersion alone would induce a positive correlation between $\sigma_{\rm RM,rest}$ and $z$. Radio luminosity densities were k-corrected using each source's in-band spectral index,
\begin{equation}
    L_\nu = 4\pi D_L(z)^2\, S_\nu\,(1+z)^{-(1+\alpha)},
    \label{eq:kcorr}
\end{equation}
where $D_L(z)$ is the luminosity distance and $S_\nu$ the observed SPICE-RACS DR2 total-intensity flux density, adopting a flat $\Lambda$CDM cosmology ($H_0=70$\,km\,s$^{-1}$\,Mpc$^{-1}$, $\Omega_m=0.3$).

Of the 100 sources, 28 have a redshift (15 spectroscopic, 8 photometric and 5 from NED\rev{; \citealt{NED}}); this subsample forms the basis of the analysis below. Because this subsample is small, and because $\sigma_{\rm RM,wtd}$ is inflated by unconstrained second components for about 40~per cent of the sample (Section~\ref{sec:weighted}), the results should be read as a first look rather than a definitive measurement of evolution in this population.

\subsection{Partial correlation analysis}
\label{sec:redepol_partial}

To disentangle the dependence of $\sigma_{\rm RM,rest}$ on redshift and radio luminosity, which are correlated in our flux-limited sample, we performed partial rank-correlation analyses. For variables $X$ and $Y$ with a control variable $Z$, we first removed their linear dependence on $Z$ by fitting

$$
X = a_X + b_X Z + \epsilon_X, \qquad
Y = a_Y + b_Y Z + \epsilon_Y,
$$

where $\epsilon_X$ and $\epsilon_Y$ are the corresponding residuals. The partial correlation coefficient was then calculated as the Spearman rank correlation between these residuals,

$$
\rho_{XY\cdot Z} = \mathrm{Spearman}(\epsilon_X,\epsilon_Y).
$$

We applied this method to quantify the dependence of $\sigma_{\rm RM,rest}$ on redshift while controlling for radio luminosity, $\rho_{\sigma_{\rm RM,rest},,z,\cdot,\log L}$, and the dependence on radio luminosity while controlling for redshift, $\rho_{\sigma_{\rm RM,rest},,\log L,\cdot,z}$. This provides a measure of the correlation with each variable after accounting for the covariance between redshift and luminosity.

Since our model set carries no independent classification of the Faraday structure (e.g.\ thin, internal, external or mixed), we split the sample by the number of astrophysical EFD components in the preferred model, as in Section~\ref{sec:beta_vs_alpha_sigmaRM}: single-EFD sources (m1, m2, m4) and two-EFD sources (m3, m5). As noted in Section~\ref{sec:fits}, the second component is unconstrained in most two-EFD sources, so this split separates sources with and without an additional depolarising envelope rather than cleanly separating one- and two-screen geometries.

\begin{figure}
    \centering
    \includegraphics[width=\columnwidth]{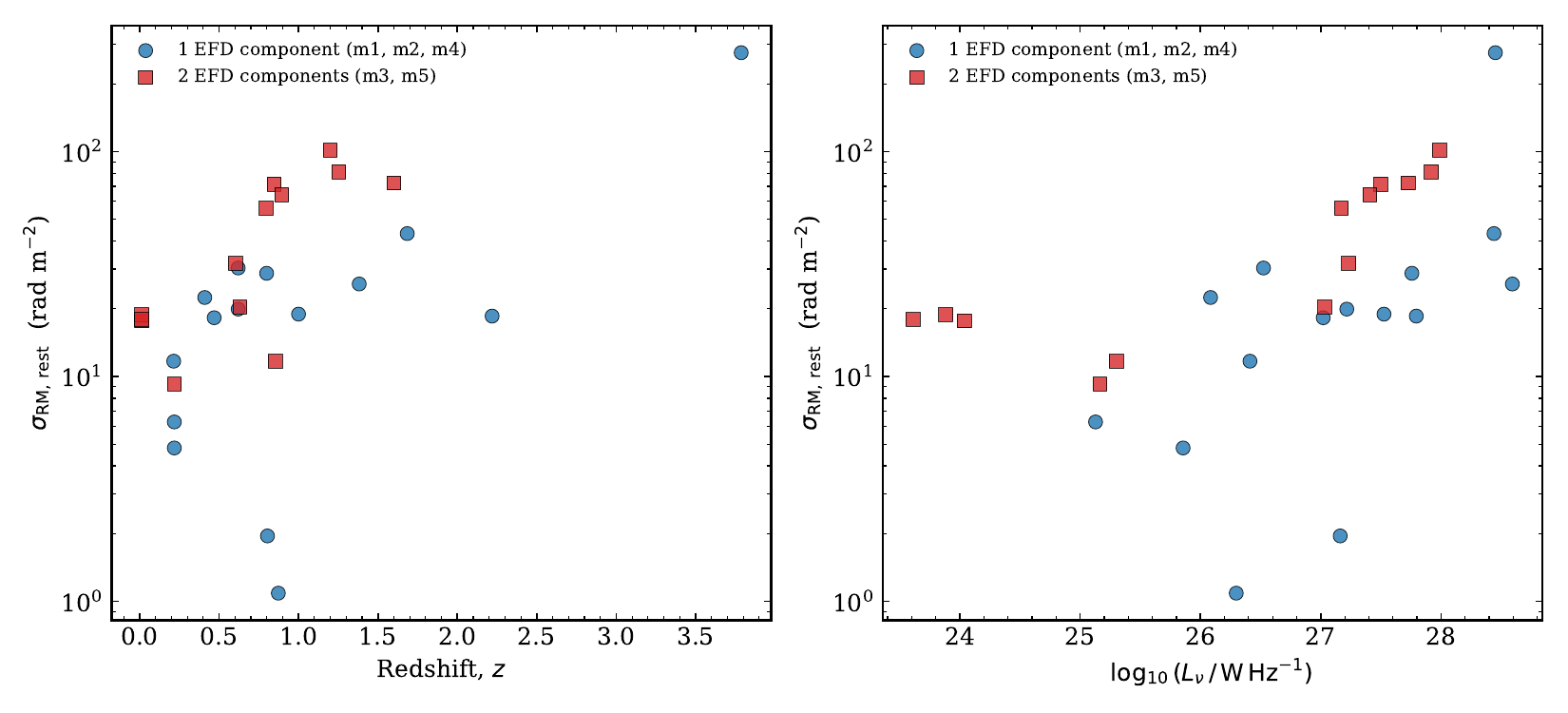}
    \caption{Rest-frame Faraday dispersion $\sigma_{\rm RM,rest}$
    (Equation~\ref{eq:sigmaRMrest}) versus redshift (left) and k-corrected
    radio luminosity density (right) for the 28 sources with
    redshifts, colour-coded by the number of astrophysical EFD
    components in the preferred QU model (\rev{blue circles}: one; \rev{red squares}: two).}
    \label{fig:sigmaRM_rest_class}
\end{figure}

For the full 28-source subsample, the partial correlation between $\sigma_{\rm RM,rest}$ and redshift is $\rho_{\sigma_{\rm RM,rest},\,z\,\cdot\,\log L}=0.35$ ($p=0.07$), and that with luminosity is $\rho_{\sigma_{\rm RM,rest},\,\log L\,\cdot\,z}=-0.14$ ($p=0.46$): a positive but only marginal redshift trend, and no significant luminosity dependence. Splitting by component number, the residual redshift correlation is of comparable strength for single-EFD ($N=15$; $\rho=0.49$, $p=0.07$) and two-EFD ($N=13$; $\rho=0.50$, $p=0.08$) sources. The residual luminosity correlation has inconsistent signs between the two groups (single-EFD: $\rho=-0.52$, $p=0.04$; two-EFD: $\rho=0.29$, $p=0.34$); the single-EFD value is only nominally significant and would not remain so after accounting for the number of correlations tested. Figure~\ref{fig:sigmaRM_rest_class} shows $\sigma_{\rm RM,rest}$ against $z$ and $\log L_\nu$ for both groups.

\subsection{Flat- versus steep-spectrum sources}
\label{sec:redepol_specclass}

Following S17, we examined whether the marginal redshift trend persists once the sample is split by spectral shape. Of the 28 sources with redshifts, 9 are flat-spectrum ($\alpha\geq-0.5$) and 19 steep-spectrum ($\alpha<-0.5$; Section~\ref{sec:beta_vs_alpha_sigmaRM}). As in S17, we use the Spearman rank correlation coefficient (cc) and its significance ($p$) for $\sigma_{\rm RM,rest}$ versus $z$ in each subsample, together with the partial correlations controlling for luminosity.

For the flat-spectrum sources we find no significant correlation between $\sigma_{\rm RM,rest}$ and redshift (cc$=0.41$, $p=0.28$; partial $\rho=0.42$, $p=0.26$). The steep-spectrum sources show a similarly weak trend (cc$=0.44$, $p=0.06$; partial $\rho=0.21$, $p=0.40$). Restricting further to steep-spectrum sources with a single EFD component ($N=12$), the closest analogue to the ``cleanest'' subsample of S17, the correlation with redshift essentially vanishes (cc$=0.17$, $p=0.59$; partial $\rho=-0.34$, $p=0.29$), in close agreement with S17's result for their steep-spectrum, single-component subsample (cc$=0.17$, $p=0.43$) despite the very different sample sizes and selection. In no subsample does the partial correlation with luminosity, controlling for redshift, reach statistical significance.

\begin{figure}
    \centering
    \includegraphics[width=\columnwidth]{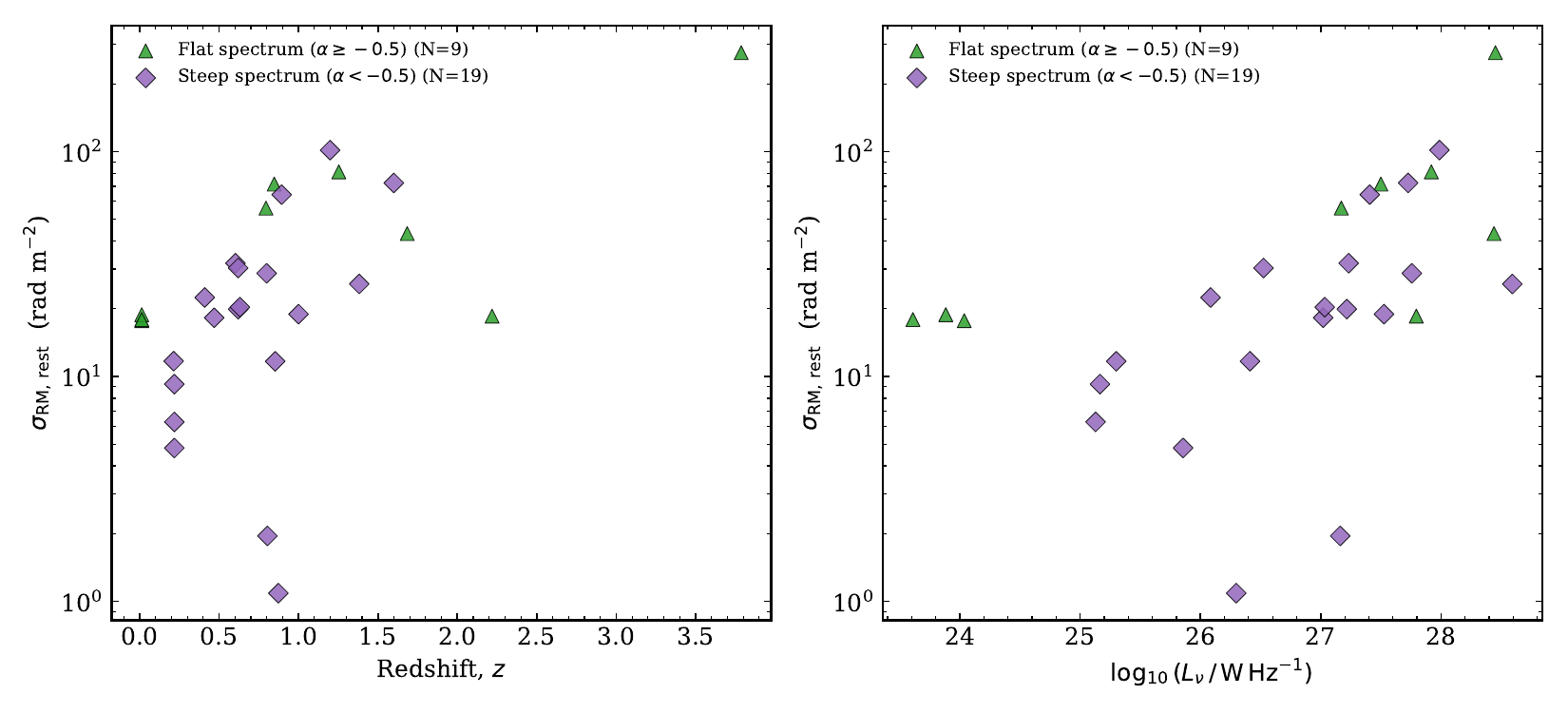}
    \caption{Rest-frame Faraday dispersion $\sigma_{\rm RM,rest}$
    versus redshift (left) and k-corrected radio luminosity density
    (right), split by spectral class: flat spectrum
    ($\alpha\geq-0.5$, \rev{green triangles}, $N=9$) and steep spectrum
    ($\alpha<-0.5$, \rev{purple diamonds}, $N=19$).}
    \label{fig:sigmaRM_rest_specclass}
\end{figure}

These results provide only weak and inconsistent evidence for redshift evolution of $\sigma_{\rm RM,rest}$ among the 28 sources with redshifts. The full subsample shows a marginal positive partial correlation with redshift after controlling for luminosity ($\rho=0.35$, $p=0.07$), but this trend does not strengthen, and in the steep-spectrum, single-EFD subsample it essentially disappears (cc$=0.17$, $p=0.59$), once we isolate sources less affected by spectral shape and Faraday structural complexity. This parallels S17's conclusion that their sample showed no robust evidence for evolution of the rest-frame Faraday dispersion once steep-spectrum, single-component sources were examined in isolation. Part of the marginal trend in the full subsample may arise from the redshift--luminosity covariance of a flux-limited sample \citep{Beck12, Heald15, Rappaz24, Anderson_2015, Pasetto_2018}, and part from the $(1+z)^2$ correction applied to dispersion that is produced in the Galactic foreground rather than at the source (Section~\ref{sec:galactic_RM}). Comparing the observed-frame $\sigma_{\rm RM,wtd}$ with redshift, and restricting the analysis to sources whose dispersion is well constrained and not consistent with the Galactic foreground, would separate these effects.

We emphasise that this analysis is limited by the small number of sources with redshifts ($N=28$ of 100, falling to $N=9$--19 when split by spectral class and $N=12$ for the steep-spectrum, single-EFD subsample). Spectroscopic or photometric redshifts for the full sample would be needed to place these results on a firmer statistical footing and to test whether the trends reported for larger, flux-limited samples (e.g.\ S17) also hold for this Faraday-complex population \citep{Browne_Marcha_93, Wall97}.

\section{Summary and Conclusions}
\label{sec:discussion}

We have presented a broadband polarimetric analysis of 100 Faraday-complex sources selected from SPICE-RACS DR2, modelling their fractional Stokes \(q\) and \(u\) spectra across the ASKAP band (799.5--1087.5~MHz) with a Bayesian QU-fitting framework. In this framework, the astrophysical emission is described by one or two external Faraday dispersion (EFD) components, and residual instrumental leakage by a Faraday-thin or Burn-slab term. The goal of this work was to quantify how often, and in what form, Faraday complexity is required in this sample. We also tested whether the resulting depolarisation properties trace the sources and their environments, the Galactic foreground, or cosmic evolution.

\subsection{Summary of main results}

The preferred models describe the observed \(q(\lambda^2)\) and \(u(\lambda^2)\) spectra reasonably well, with a median reduced \(\chi_r^2\approx2.5\) (range 0.89--39.0; 36 sources have \(\chi_r^2<2\) and 61 have \(\chi_r^2<3\)). Part of the excess reflects flux-proportional systematics that the thermal-noise uncertainties do not capture, since \(\chi_r^2\) increases with total intensity (\(\rho=0.44\)) but not with fractional polarisation. The 21 sources with \(\chi_r^2>5\), however, are dominated by the single-EFD slab model (15 are m4), and they probably require structure beyond our model set.

A model with no leakage term (m1) is preferred for only 7 of the 100 sources. The remaining 93 require an instrumental leakage component: 38 a Faraday-thin term and 55 a Burn slab, with m4 the single most common model. The astrophysical emission splits evenly between one (50) and two (50) EFD components. In 41 of the two-component fits, however, the second component is unconstrained and acts as a broad depolarising envelope, so genuine two-component structure is established for only 9 sources. Overall, 74~per cent of the sample requires a significant Faraday dispersion in at least one component, and 26~per cent is consistent with being Faraday thin.

The derived Faraday parameters span a wide range. The polarisation-weighted Faraday dispersion has a median \(\sigma_{\rm RM,wtd}\approx9.9~{\rm rad\,m^{-2}}\), falling to \(4.6~{\rm rad\,m^{-2}}\) for the well-constrained subset. Eighteen sources lie below \(1~{\rm rad\,m^{-2}}\) and 35 above \(15~{\rm rad\,m^{-2}}\); 32 of the latter host unconstrained second components rather than genuinely strong dispersion. The weighted RM has a median \({\rm RM}_{\rm wtd}\approx22~{\rm rad\,m^{-2}}\) and spans \(-225\) to \(+847~{\rm rad\,m^{-2}}\). Of these sources, 44 exceed \(|{\rm RM}_{\rm wtd}|=100~{\rm rad\,m^{-2}}\) and eight exceed \(300~{\rm rad\,m^{-2}}\). The depolarisation slope \(\beta\) spans \(-4.12\) to \(+3.06\) with a median \(\beta_{\rm med}\approx-0.35\). Of the 65 sources that depolarise towards long wavelengths, 32 have \(\beta<-1\) and 14 have \(\beta<-2\); the other 35 re-polarise. The observed (integrated) polarisation is uniformly low, with a median of 1--1.6~per cent, and the model values agree closely with the catalogue fractional polarisation (\(\rho=0.97\)).

\subsection{Instrumental leakage and astrophysical Faraday structure}

A leakage term is needed in 93 of 100 sources. This shows that, at the sensitivity and spectral resolution of SPICE-RACS DR2, residual instrumental polarisation is detectable in almost every high-significance source and must be modelled explicitly rather than assumed negligible. Its amplitude is \(\lesssim1.6\)~per cent in all sources except RACS\_0348$-$28\_15782 (6.9~per cent), whose fit should be treated with caution. The slab-leakage RMs of the m4 fits cluster into two narrow groups, at \(+2.1\) to \(+3.0\) and \(-4.5\) to \(-6.0~{\rm rad\,m^{-2}}\). Sources in the same RACS field always share a group, but neither group is confined on the sky, so the offset is most plausibly set per observation (e.g.\ by calibration or ionospheric conditions) rather than by a Faraday screen on the sky.

This instrumental complexity should not be conflated with astrophysical complexity. Once the leakage term is separated out, the astrophysical Faraday structure of most sources is described by a single EFD component. Only a small minority (9 sources) show convincing evidence for two physically distinct, well-constrained components.

Where genuine dispersion is detected, it is modest but still important. For the well-constrained subset, the median \(\sigma_{\rm RM,wtd}\) of \(4.6~{\rm rad\,m^{-2}}\) is enough to produce substantial depolarisation within the ASKAP band, since \(|p|\propto\exp(-2\sigma_{\rm RM}^2\lambda^4)\) falls steeply once \(\sigma_{\rm RM}\gtrsim5\)--\(10~{\rm rad\,m^{-2}}\). The inferred dispersions are effective, beam-averaged quantities: only 71 of the 100 sources have a non-zero deconvolved major axis, and many are at most marginally resolved. The fits also show that, within our band, the intrinsic polarised fraction and the dispersion are strongly degenerate. \(p_0\) correlates with \(\sigma_{\rm RM,wtd}\) at \(\rho=0.79\) and \(0.64\) for one- and two-EFD sources, and the data constrain the depolarised product \(p_0\,e^{-2\sigma_{\rm RM}^2\lambda^4}\) much better than either parameter alone. A large \(\sigma_{\rm RM}\) is therefore robust only where \(p(\lambda^2)\) shows measurable curvature across the band. Finally, every astrophysical component in our model set is an EFD, and both external and internal dispersion produce the same \(\lambda^4\) signature over our comparatively narrow bandwidth. The data therefore cannot distinguish a turbulent external screen from internal Faraday rotation mixed with the emitting plasma.

\subsection{The Galactic foreground contribution}

A substantial part of the fitted Faraday rotation is not intrinsic to the sources. In 47 of the 100 sources, at least one astrophysical component is consistent with the Galactic foreground RM \citep{Hutschenreuter_2022}. In 41 of these, the matching component is well constrained, with a median offset of only \(7~{\rm rad\,m^{-2}}\) (\(0.4\,\sigma_{\rm Gal}\)). Most of these matching components have \(|{\rm RM}|>100~{\rm rad\,m^{-2}}\), up to \(1198~{\rm rad\,m^{-2}}\) for RACS\_1754$-$23\_4870. For these sources the large RMs are therefore mainly Galactic, and the source and its environment contribute at most of order \(\sigma_{\rm Gal}\) (median \(18~{\rm rad\,m^{-2}}\)).

The latitude dependence supports this picture. The catalogue RMs are strongly anti-correlated with \(|b|\) (\(\rho=-0.56\)), but the residual after subtracting \({\rm RM}_{\rm Gal}\) shows no significant latitude dependence (\(\rho=-0.12\), \(p=0.24\)). The latitude trend is thus carried by the Milky Way, which the Galactic RM reconstruction reproduces well in bulk. The match fraction is much higher near the plane (43 of 77 sources at \(|b|\le20^\circ\), against 4 of 23 at higher latitude), but this mainly reflects the larger map uncertainty at low latitude. With a fixed tolerance of \(20~{\rm rad\,m^{-2}}\) the two fractions are similar. The high-latitude sources, whose residuals of a few tens of \({\rm rad\,m^{-2}}\) are resolved rather than hidden within \(\sigma_{\rm Gal}\), are therefore the cleanest candidates for Faraday rotation associated with the sources or their environments. Conversely, the largest offsets, such as those of the RACS\_1342$-$60 components at \(b\approx1.7^\circ\), more likely reflect small-scale Galactic structure that the Galactic RM reconstruction does not resolve.

Faraday dispersion is present whether or not the RM matches the foreground: the median \(\sigma_{\rm RM}\) is 4.2 and \(5.1~{\rm rad\,m^{-2}}\) for matching and non-matching components, respectively. The depolarisation of these sources is therefore not caused by an RM offset from the foreground. It requires RM fluctuations of a few \({\rm rad\,m^{-2}}\) on beam scales, from small-scale Galactic turbulence or from the sources' own environments.

\subsection{Intrinsic and observed polarisation}

The fitted intrinsic polarisation depends much more on the number of astrophysical components than on spectral class. Flat- and steep-spectrum sources do not differ significantly in the weighted intrinsic degree of polarisation (median 7.3 and 10.2~per cent; \(p=0.22\)). Two-EFD sources, by contrast, have median values roughly an order of magnitude above those of one-EFD sources: 20.5 and 42.6~per cent against 1.1 and 3.3~per cent for flat and steep spectra. This separation does not appear in the observed polarisation, whose median is 1.0 and 1.6~per cent for one- and two-EFD sources. As a result, the depolarisation ratio \({\rm DP}=p_{\rm int}/p_{0,{\rm tot}}\) is 0.66 for one-EFD sources but only 0.05 for two-EFD sources. In most two-EFD fits, two strongly polarised components nearly cancel at the observed wavelengths. Because the data determine the net polarisation much better than the individual amplitudes, these large \(p_0\) values are upper estimates rather than evidence for intrinsically highly ordered fields. For the same reason, \(\sigma_{\rm RM,wtd}\) of two-EFD sources characterises the model more than the observed emission.

Among one-EFD sources, the intrinsic polarisation decreases with increasing spectral index (\(\rho=-0.46\)). The ten flat-spectrum, single-EFD sources have \(p_0\le7.3\)~per cent (median 1.1~per cent) and negligible Faraday dispersion (median \(\sigma_{\rm RM}=0.4~{\rm rad\,m^{-2}}\)). Their low polarisation is therefore intrinsic rather than caused by depolarisation, consistent with compact, synchrotron self-absorbed emission regions \citep{OSullivan_2017}.

\subsection{Spectral depolarisation and Faraday complexity}

Across the full sample, \(\beta\) and \(\sigma_{\rm RM,wtd}\) are anti-correlated (\(\rho=-0.43\)). Faraday-thin sources have a median \(\beta=+0.45\) (21 of 26 positive), whereas dispersed sources have a median of \(-0.78\) (60 of 74 negative). For the 50 single-EFD sources the relation is tight (\(r=-0.89\)), and the five steepest slopes in the sample (\(\beta\approx-3.2\) to \(-4.1\)) all belong to single-EFD sources with \(\sigma_{\rm RM}\approx10\)--\(12~{\rm rad\,m^{-2}}\). This is the behaviour expected for Gaussian external Faraday dispersion, for which \(\beta\approx-0.05\,\sigma_{\rm RM}^2\) over our band. The observed slopes are somewhat shallower than this relation predicts, as expected once the leakage term and the noise floor at long wavelengths flatten the spectra. The model-independent slope and the QU-fitted dispersion therefore give a mutually consistent description of the depolarisation of these sources. Because both quantities come from the same spectra, however, this agreement does not by itself establish whether the dispersion is external or internal.

The 50 two-EFD sources depart clearly from this relation, showing only a weak anti-correlation (\(r=-0.31\)) and \(\beta\) values clustering near zero even at large \(\sigma_{\rm RM,wtd}\). This departure is largely explained by the unconstrained second components. Their large, poorly determined \(\sigma_{\rm RM}\) (\(\approx17\)--\(25~{\rm rad\,m^{-2}}\)) inflates the weighted dispersion without contributing correspondingly to the observed depolarisation. For the nine sources with two well-constrained components, \rev{and only for them,} beating between polarisation vectors rotating at different rates is the more plausible origin of any \(\beta\)--\(\sigma_{\rm RM}\) mismatch. Component multiplicity alone, however, is not a strong predictor of \(\beta\): the median slopes of two- and single-EFD sources (\(-0.35\) and \(-0.45\)) do not differ significantly (KS \(p=0.18\)).

Re-polarisation (\(\beta>0\)) occurs in 35~per cent of the sample. This is higher than in flux-limited comparison samples (21--23~per cent; \citealt{Farnes_2014, OSullivan_2017}), consistent with our pre-selection for Faraday complexity. It is concentrated among the Faraday-thin sources (21 of 35). In these sources a rising \(p(\lambda^2)\) cannot be produced by a single EFD component and requires interference between components with different RMs, whether astrophysical, instrumental, or both. Flat-spectrum sources re-polarise somewhat more often than steep-spectrum sources (41 versus 33~per cent; median \(\beta=-0.22\) and \(-0.54\)), as found by \citet{OSullivan_2017}, but the difference is not statistically significant in our sample (KS \(p=0.11\)). Taken together, these results show that spectral depolarisation in this sample is governed jointly by the dispersion of the dominant Faraday component and by the number and relative strength of interfering components. Neither factor alone is sufficient to predict \(\beta\).

\subsection{Evolution with redshift and radio power}

For the 28 sources with known redshifts, we find only a marginal positive partial correlation between the rest-frame Faraday dispersion \(\sigma_{\rm RM,rest}\) and redshift after controlling for luminosity (\(\rho=0.35\), \(p=0.07\)). We find no significant partial correlation with luminosity after controlling for redshift (\(\rho=-0.14\), \(p=0.46\)). The redshift trend is of similar, marginal strength for single-EFD (\(\rho=0.49\)) and two-EFD (\(\rho=0.50\)) sources, while the luminosity trend has inconsistent signs between the two groups. The marginal redshift signal does not strengthen when the sample is restricted to sources less affected by spectral shape and Faraday structural complexity. For the steep-spectrum, single-EFD subsample (\(N=12\)), the correlation essentially vanishes (cc\(=0.17\), \(p=0.59\)), in close agreement with the equivalent subsample of \citet{OSullivan_2017}.

We therefore do not find robust evidence, within this sample, that radio sources at earlier cosmic epochs reside in systematically more turbulent or strongly magnetised environments. Any such trend, if present, is at most comparable in strength to the redshift--luminosity covariance expected in a flux-limited sample. Part of the residual signal may also be an artefact of applying the \((1+z)^2\) rest-frame correction to Faraday dispersion that originates in the foreground Milky Way rather than at the source.

This null result should be read with caution. Only 28 of the 100 sources have redshifts, falling to 9--19 once split by spectral class and to 12 for the cleanest steep-spectrum, single-component subsample. In addition, \(\sigma_{\rm RM,wtd}\) is unreliable for roughly 40~per cent of the parent sample because of the unconstrained second EFD components.

\begin{acknowledgments}
AG acknowledges the Inter-University Centre for Astronomy and Astrophysics (IUCAA), Pune, for support through its Associateship Programme and for providing access to the computational facilities used in this work. \rev{This research has made use of the NASA/IPAC Extragalactic Database (NED), which is funded by the National Aeronautics and Space Administration and operated by the California Institute of Technology.} 
\end{acknowledgments}

\begin{contribution}
DB helped in preparing the final draft of the manuscript. AG conceived the project, guided the methodology, and contributed to writing and finalising the manuscript. 
\end{contribution}

\bibliography{main}{}
\bibliographystyle{aasjournalv7}

\end{document}